# Non-Singular Finite Orbit-Pair Coordinates for Rendezvous at Any Separation

Thomas V. Peters,[*]
*ClearSpace Today SA, Luxembourg, L-1911, Luxembourg*

**Rendezvous trajectories are usually designed with linear relative motion, which is accurate only while the spacecraft are close, and with relative orbital elements, which are singular for equatorial orbits, and, in many cases, for circular ones. This paper introduces finite orbit-pair coordinates, computed directly from the equinoctial elements of two spacecraft. The coordinates are exact at any separation and regular for circular and equatorial orbits; only retrograde equatorial orbits remain excluded. They have a simple geometric meaning: the relative plane and the relative shape are points on an inclination sphere and an eccentricity sphere, respectively. The along-track phase is corrected by triangle areas on these spheres, so that it measures only the relative timing of the spacecraft. In these coordinates the classical impulsive maneuvers become exact: cotangential transfers, crossing maneuvers, relative-node plane changes, drift adjustment, and safe orbits through a prescribed alignment point. Linearization recovers the established linear theory. A published rendezvous strategy is revisited at a larger scale: designed with the finite coordinates, it meets its alignment point exactly, whereas the miss distance of the linear design grows with the square of the range. The finite coordinates thus extend closed-form maneuver design from proximity operations to far-range rendezvous.**

## Nomenclature

| | | |
|---|---|---|
| $a$ | = | semimajor axis, km |
| $B, N, V$ | = | binormal, normal, and along-velocity components of the relative position in the velocity frame, km |
| $\mathbf{C}$ | = | finite orbit-pair coordinates $[C_1 \quad \cdots \quad C_6]^{\mathrm{T}}$, km |
| $\mathbf{E}$ | = | equinoctial element vector $[a \quad \lambda \quad h \quad k \quad p \quad q]^{\mathrm{T}}$ |

[*] Principal GNC Engineer, Technology Department.

| | | |
|---|---|---|
| $\mathbf{e}, e$ | = | eccentricity vector $[k \quad h]^{\mathrm{T}}$ in the equinoctial frame, and its magnitude |
| $\hat{\mathbf{e}}_f, \hat{\mathbf{e}}_g, \hat{\mathbf{e}}_w$ | = | unit vectors of the equinoctial frame; $\hat{\mathbf{e}}_w$ is the orbit pole |
| $h, k$ | = | eccentricity-vector components of the equinoctial elements |
| $i$ | = | inclination, rad |
| $L$ | = | true longitude, rad |
| $n$ | = | mean motion, rad/s |
| $P_1(L), P_2(L)$ | = | crossing and transfer polynomials, km |
| $p, q$ | = | equinoctial plane variables |
| $r$ | = | orbital radius, km |
| $\hat{\mathbf{r}}(L), \hat{\mathbf{t}}(L)$ | = | in-plane radial and transverse unit vectors at true longitude L |
| $S$ | = | semi-latus rectum, km |
| $v, v_\theta, v_c$ | = | orbital, transverse, and circular speeds, km/s |
| $\Delta V, \Delta \mathbf{v}$ | = | impulse magnitude and vector, m/s |
| $\alpha_0$ | = | principal dihedral angle between the orbital planes, rad |
| $\gamma$ | = | flight-path angle, rad |
| $\delta\mathbf{C}, \delta\mathbf{E}, \delta\mathbf{Y}$ | = | linearized orbit-pair coordinates, element differences, and Yamanaka–Ankersen-type constants |
| $\eta$ | = | eccentricity factor, $\sqrt{1 - h^2 - k^2}$ |
| $\theta_i$ | = | connection angle: signed area of the inclination-sphere triangle, rad |
| $\theta_e$ | = | apse correction: signed area of the eccentricity-sphere triangle, rad |
| $\lambda, \Delta\lambda$ | = | mean longitude and principal mean-longitude difference, rad |
| $\mu$ | = | gravitational parameter, $\mathrm{km}^3/\mathrm{s}^2$ |
| $\rho, \sigma, \kappa$ | = | position, radial-velocity, and speed functions of the true longitude (Sec. II.A) |
| $\Phi$ | = | dynamic phase, rad |
| $\Omega, \omega, \varpi$ | = | right ascension of the ascending node, argument of periapsis, and longitude of periapsis, rad |

*Subscripts*

| | | |
|---|---|---|
| $1, 2$ | = | reference (target) orbit and secondary orbit |
| $\mathrm{T}$ | = | transported into the plane of orbit 1 |
| $\mathrm{rn}$ | = | relative node |

# I. Introduction

RELATIVE motion has been studied since Hill’s lunar theory [1] and the Clohessy–Wiltshire equations for nearby spacecraft on circular orbits [2]. Tschauner and Hempel extended the linear theory to eccentric reference orbits [3], and Yamanaka and Ankersen gave a compact state-transition matrix for that case [4]; surveys and textbooks cover these models and their perturbed extensions [5–7], on which formation flying, proximity operations, on-orbit servicing, and active debris removal depend.

In many of these applications the relative geometry of two orbits matters more than either absolute state, which has motivated relative orbital element (ROE) descriptions [8–11]. ROE expose the geometry of the relative trajectory directly, and eccentricity–inclination vector separation for passive safety [9], closed-form impulsive reconfiguration [12, 13], and state-transition matrices in perturbed orbits [10, 11] follow naturally from them.

Analytical rendezvous methods are also naturally geometric: cotangential transfers [14–17], non-drifting transfers [18], orbit-crossing maneuvers, and plane changes at a relative node are defined by relations between two neighboring conics rather than by Cartesian states. This paper builds on the C-elements of Peters and Noomen [15], relative orbital elements defined by the solution of the linear cotangential transfer, in which orbit intersection, trajectory safety, and safe orbits take a simple form. Their nonlinear cotangential transfer already defines the size and shape coordinates $C_1$, $C_2$, and $C_3$ as finite quantities; the present work adds finite relative-plane coordinates $C_5$ and $C_6$ and a finite phase coordinate $C_4$. The closed-form cotangential transfers between coplanar elliptic orbits of Zhang et al. [16, 17] appear as a special case.

The coordinates and maneuvers are developed for unperturbed Keplerian motion. Perturbations can enter through $J_2$ formulations in differential equinoctial elements [10, 19], through the mean elements of semi-analytic theory [20, 21], or by pre-compensation in maneuver planning [13, 15].

Three limitations motivate the present work. Many ROE sets inherit the singularities of classical elements at zero eccentricity or inclination. Circular relative motion is often obtained as a limit rather than as a regular member of one framework. Moreover, although ROE are defined by finite element differences, they are used as differential coordinates on the tangent space of the relative-motion manifold [22]: the relative state and its evolution follow from linear maps [9, 11], which suit formation flying but not finite plane rotations, orbit crossings, and nonlinear maneuvers.

Exact non-singular representations such as the nodal elements of Leomanni et al. [23] describe an instantaneous relative state for propagation and estimation rather than the orbit pair for maneuver design. Exact solutions also exist for the relative motion itself: Condurache and Martinuşi give the relative state in the rotating frame of the chief in closed vectorial form, as the Keplerian motion of the deputy precessing with that frame, and show that the Hill–Clohessy–Wiltshire solution is its first-order approximation [24]. The present coordinates describe the time-invariant geometry behind such solutions: the conic of the deputy in the equinoctial frame of the chief, from which the relative state at any time follows through the inverse transformation.

This paper makes two principal contributions. First, it constructs a finite, directed orbit-pair coordinate vector $\mathbf{C}$ directly from two sets of equinoctial elements, describing relative size, transported in-plane shape, dynamic phase, and relative-plane orientation, with exact forward and inverse transformations on an explicitly stated domain. The coordinates describe an ordered pair: exchanging the reference orbit is a transformation, not a change of sign (Sec. II.G). Their geometry is described on two spheres, the inclination sphere for the orbit plane and the eccentricity sphere for the orbit shape. On the inclination sphere, the relative-plane coordinates are a scaled Rodrigues parameterization of the principal plane rotation, and a finite connection angle, the area of a triangle on the sphere, transports eccentricity and phase between the planes. A dynamic phase coordinate is formed from the mean-longitude difference by removing two corrections, the areas swept on the two spheres; it remains regular for circular and equatorial orbits.

Second, finite nonlinear maneuvers are formulated in a unified framework. Exact cotangential, orbit-crossing, and relative-node maneuvers are expressed directly in the finite coordinates; a cotangential transfer followed by a relative-node maneuver places the chaser exactly on the target orbit, with only an along-track separation remaining. Together with drift adjustment and non-drifting transfers, they form one framework, finite and linearized, for elliptic, circular, and equatorial orbits alike: the Jacobian of the finite map at coincident orbits equals the linear C-element transformation [15] and admits a non-singular mapping to Yamanaka–Ankersen-type constants [4, 18].

The second contribution is the main practical benefit: the finite counterparts of the linear maneuvers of Refs. [15, 18] generalize the Hohmann transfer and the radial hops of circular-orbit rendezvous [7] to elliptic orbits. It complements the eccentric ROE of Takubo and D’Amico [25], which resolve the first-order geometry in the velocity–normal–binormal frame, as the C-set does in Ref. [15]; the present coordinates are a finite, non-singular counterpart of that geometry.

Equinoctial elements [20, 26] replace eccentricity and inclination angles with non-singular variables; Hintz [27] surveys alternative element sets and their singularities, and recent extensions include generalized equinoctial elements [28] and a set based on modified Rodrigues parameters that keeps the elements finite at retrograde equatorial orbits [29]. Of these, the modified equinoctial elements of Walker et al. [30] are closest to the present coordinates, which likewise use the semi-latus rectum, so that $C_1$ is a difference of semi-latus recta, and order the eccentricity components as theirs, $\mathbf{e} = [k \quad h]^{\mathrm{T}}$. Gim and Alfriend formulated linear relative motion in differential equinoctial elements [19], but equinoctial elements have rarely been used for finite relative geometry and rendezvous design.

A geometric structure underlies the construction, and stereographic projection is its common thread. The plane variables $p$ and $q$ and the scaled eccentricity components $\beta(k, h)$, with $\beta = 1/(1 + \eta)$, are stereographic coordinates on two spheres: an inclination sphere of plane orientations and an eccentricity sphere of orbit shapes, whose polar angle $\varphi$ ($\sin \varphi = e$) is the maximum flight-path angle. Plane and shape are thereby treated symmetrically, as the eccentricity and inclination vectors are in vector separation [9], and each phase correction is the signed area of a spherical triangle (Secs. II.C, II.D, and II.E). Table 1 summarizes the two parallel geometries.

No node, periapsis, or argument of latitude is ever formed, so near-circular and near-equatorial pairs, such as geostationary satellites, are regular points rather than limits; the maps and maneuvers are closed form, apart from a Newton iteration for the alignment of a safe orbit (Sec. V).

## II. Finite Orbit-Pair Coordinates

This section defines a finite coordinate vector for a pair of Keplerian orbits given in equinoctial elements. Unlike differential ROE, the coordinates are exact at any separation and do not require the secondary orbit to lie in an infinitesimal neighborhood of the reference orbit.

### A. Equinoctial Orbit Description

Consider two elliptic orbits with equinoctial element vectors

$$\mathbf{E}_j = [a_j \quad \lambda_j \quad h_j \quad k_j \quad p_j \quad q_j]^{\mathrm{T}}, \qquad j = 1,2 \tag{1}$$

with the convention [20, 26]

$$\begin{aligned}
&h = e \sin \varpi, \quad k = e \cos \varpi, \\
&p = \tan i/2 \sin \Omega, \quad q = \tan i/2 \cos \Omega, \\
&\lambda = M + \varpi, \quad \varpi = \omega + \Omega
\end{aligned} \tag{2}$$

The variables $h$ and $k$ remain defined for circular orbits, and $p$ and $q$ remain defined for equatorial orbits. This is the direct element set (retrograde factor I = +1), which is singular only at $i = 180°$; a retrograde set with I = −1 covers that case [20, 21]. The equinoctial frame has the unit vectors [20, 21]

$$
\begin{aligned}
\hat{\mathbf{e}}_f &= \tfrac{1}{G}\begin{bmatrix} 1+q^2-p^2 \\ 2pq \\ -2p \end{bmatrix}, \qquad
\hat{\mathbf{e}}_g = \tfrac{1}{G}\begin{bmatrix} 2pq \\ 1-q^2+p^2 \\ 2q \end{bmatrix}, \qquad
\hat{\mathbf{e}}_w = \tfrac{1}{G}\begin{bmatrix} 2p \\ -2q \\ 1-p^2-q^2 \end{bmatrix}, \\
G &= 1+p^2+q^2
\end{aligned}
\tag{3}
$$

where $\hat{\mathbf{e}}_f$ lies in the orbit plane at an angle $\Omega$ before the ascending node, $\hat{\mathbf{e}}_g$ completes the in-plane pair, $\hat{\mathbf{e}}_w$ is the orbit pole, and the true longitude $L$ is measured from $\hat{\mathbf{e}}_f$. The equinoctial unit vectors, resolved in the inertial frame, form the matrix $\mathbf{R} = [\hat{\mathbf{e}}_f \quad \hat{\mathbf{e}}_g \quad \hat{\mathbf{e}}_w]$, which transforms coordinates from the equinoctial frame to the inertial frame; its transpose is the attitude matrix of the equinoctial frame. Read actively, $\mathbf{R}$ rotates $\hat{\mathbf{z}}$ onto the orbit pole $\hat{\mathbf{e}}_w$. The eccentricity vector, resolved in this frame, is $\mathbf{e} = [k \quad h]^{\mathrm{T}}$, and the in-plane unit vectors at true longitude $L$ are $\hat{\mathbf{r}}(L) = [\cos L \quad \sin L]^{\mathrm{T}}$ and $\hat{\mathbf{t}}(L) = [-\sin L \quad \cos L]^{\mathrm{T}}$. Define

$$
\eta^2 = 1 - h^2 - k^2, \qquad S = a\,\eta^2 > 0 \tag{4}
$$

where $S$ is the semi-latus rectum. The symbol $S$ is used instead of $p$ to avoid confusion with the equinoctial plane variable $p$. With

$$
\rho = 1 + k\cos L + h\sin L, \qquad \sigma = k\sin L - h\cos L, \qquad \kappa = \sqrt{2\rho - \eta^2} \tag{5}
$$

and the speed scale $w = \sqrt{\mu/S}$, the radius, speed, and flight-path angle at true longitude $L$ are $r = S/\rho$, $v = w\kappa$ and $\tan\gamma = \sigma/\rho$, and the radial and transverse velocity components are $w\sigma$ and $w\rho$; $w$ is also the radius of the hodograph (Sec. III.D). Throughout, quantities of orbits 1 and 2 carry the subscripts 1 and 2, and quantities of orbit 2 transported into plane 1 (Sec. II.D) carry the subscript T, with $k_{\mathrm{T}}$ and $h_{\mathrm{T}}$ in place of $k_2$ and $h_2$.

## B. Reading the Coordinates

The pair $(\mathbf{E}_1, \mathbf{E}_2)$ is the fundamental geometric object. Orbit 1 is the reference and orbit 2 the secondary, so the coordinates are directed (Sec. II.G). The finite orbit-pair coordinates are six functions of this pair, $\mathbf{C} = \mathcal{C}(\mathbf{E}_1, \mathbf{E}_2) = [C_1 \quad \dots \quad C_6]^{\mathrm{T}}$ in three groups: the pair $(C_1, C_4)$ of relative semi-latus rectum and relative dynamic phase; the in-plane shape vector $\mathbf{C}_{23} = [C_2 \quad C_3]^{\mathrm{T}}$; and the relative-plane vector $\mathbf{C}_{56} = [C_5 \quad C_6]^{\mathrm{T}}$. The coordinates follow from exact algebraic relations, not from a truncated expansion, yet their linearization recovers the linear C-elements (Sec. IV).

To first order in the separation, the position of spacecraft 2 in the velocity frame of spacecraft 1 (Sec. IV.A) has the same structure for every eccentricity: a constant binormal offset $C_1$; an in-plane oscillation of amplitude $C_e = |\mathbf{C}_{23}|$ that peaks at the true longitude $L_e = \tan^{-1}(C_3, C_2)$; a cross-track oscillation of amplitude $C_i = |\mathbf{C}_{56}|$ that peaks

at $L_i = \tan^{-1}(C_6, C_5)$; and an along-track position $C_4$, which drifts when the semimajor axes differ (Sec. II.E). For a circular reference orbit these are the offset, ellipse, and drift of the traveling ellipse; for an eccentric orbit only the scaling changes. The finite coordinates defined below are the exact counterparts of these quantities.

The grouping mirrors the ROE grouping into relative semimajor axis and mean longitude, eccentricity vector and inclination vector [8, 9], but the coordinates are finite rather than differential, and the classical ROE can be read as their tangent-space representation. The apse-referenced C-set of Ref. [15] does not reduce to the quasi-nonsingular ROE as $e \to 0$ [25]; resolving the coordinates in the equinoctial frame removes this difference up to the constant rotation by $\Omega$, and keeps them regular for equatorial reference orbits as well.

## C. The Inclination Sphere and Relative Plane Coordinates

The unit sphere of orbit-pole directions is called here the inclination sphere: the polar angle of the pole $\hat{\mathbf{e}}_w$ is the inclination $i$, and its azimuth is $\Omega - \pi/2$. The equinoctial plane variables are stereographic coordinates on this sphere: with $\zeta = p - \mathrm{i}q$, $\zeta = \left(\hat{\mathbf{e}}_{w,x} + \mathrm{i}\hat{\mathbf{e}}_{w,y}\right)/\left(1 + \hat{\mathbf{e}}_{w,z}\right)$ is the projection of the pole onto the equatorial plane from $-\hat{\mathbf{z}}$, the pole of retrograde equatorial orbits, which identifies the inclination sphere with the Riemann sphere [31]. Projecting from $+\hat{\mathbf{z}}$ gives the retrograde set.

Orbit 2 seen from orbit 1 is described by the relative rotation $\mathbf{R}_{12} = \mathbf{R}_1^{\mathrm{T}}\mathbf{R}_2$, which transforms coordinates from frame 2 to frame 1. Read actively, as the rotation of frame 1 into frame 2, it factors uniquely into a twist $\mathbf{R}_{\mathrm{T}}$ about the pole of orbit 1, followed by a twist-free swing $\mathbf{R}_{\mathrm{S}}$ [32]: $\mathbf{R}_{12} = \mathbf{R}_{\mathrm{S}}\,\mathbf{R}_{\mathrm{T}}$. The swing is the plane change, about the relative line of nodes through the dihedral angle $\alpha_0$, with $\cos\alpha_0 = \hat{\mathbf{e}}_{w,1} \cdot \hat{\mathbf{e}}_{w,2}$; the twist is the angle through which eccentricity vectors and longitudes must be transported between the planes.

Both parts are read off most directly in $SU(2)$, which makes the pole-pair quantities below rational in $p$ and $q$. As with a unit quaternion, a vector is represented by a $2 \times 2$ matrix and rotated by conjugation with an element $\mathbf{U}$ of $SU(2)$ [33, Sec. 1.4]. A rotation with unit Euler parameters $\varepsilon$ and Cayley–Klein parameters $\psi_0 = \varepsilon_0 + \mathrm{i}\varepsilon_3$ and $\psi_1 = \varepsilon_2 - \mathrm{i}\varepsilon_1$ [34], $\mathbf{U} = \begin{bmatrix} \psi_0 & \psi_1 \\ -\bar{\psi}_1 & \bar{\psi}_0 \end{bmatrix}$, acts on stereographic coordinates as the Möbius map [31]

$$\zeta' = \frac{\psi_0\zeta + \psi_1}{-\bar{\psi}_1\zeta + \bar{\psi}_0} \tag{6}$$

The map is homogeneous in $(\psi_0, \psi_1)$, so unnormalized Euler parameters may be used; for an equinoctial frame, the twist-free rotation that takes the inertial pole to the orbit pole, $\mathbf{U} \propto \begin{bmatrix} 1 & \zeta \\ -\bar{\zeta} & 1 \end{bmatrix}$. A twist about the pole is diagonal, $\mathrm{diag}\left(e^{-\frac{\mathrm{i}\theta}{2}}, e^{\frac{\mathrm{i}\theta}{2}}\right)$, and represents a rotation by $-\theta$ [33]; a swing has real, positive diagonal entries $\cos \alpha_0/2$. For the relative rotation,

$$\mathbf{U}_{12} \propto \mathbf{U}_1^{-1}\mathbf{U}_2 = \begin{bmatrix} c - \mathrm{i}s & \zeta_2 - \zeta_1 \\ -(\bar{\zeta}_2 - \bar{\zeta}_1) & c + \mathrm{i}s \end{bmatrix}, \qquad c = 1 + p_1 p_2 + q_1 q_2, \qquad s = q_1 p_2 - q_2 p_1 \tag{7}$$

Its Euler parameters are $(\varepsilon_0, \varepsilon_1, \varepsilon_2, \varepsilon_3)_{12} \propto (c, q_2 - q_1, p_2 - p_1, -s)$, with $c^2 + s^2 + |\zeta_1 - \zeta_2|^2 = G_1 G_2$: $c$ and $s$ are its scalar part and its component along the pole, and the other two give the relative-plane coordinates below. Comparing the diagonal entries of $\mathbf{U}_{12} = \mathbf{U}_{\mathrm{S}}\mathbf{U}_{\mathrm{T}}$, with $\mathcal{L} = \sqrt{c^2 + s^2}$,

$$c - \mathrm{i}s = \mathcal{L}\, e^{-\frac{\mathrm{i}\theta_i}{2}} \quad \Rightarrow \quad \theta_i = 2\arg(1 + \bar{\zeta}_1 \zeta_2) = 2\tan^{-1}(s, c)\,, \qquad \cos\frac{\alpha_0}{2} = \frac{\mathcal{L}}{\sqrt{G_1 G_2}} \tag{8}$$

The twist is $-\theta_i$, where $\theta_i$ is the connection angle. Undoing the swing takes $\hat{\mathbf{e}}_{f,2}$ to $\hat{\mathbf{e}}_{f,\mathrm{T}}$, which lies in plane 1 at $-\theta_i$ from $\hat{\mathbf{e}}_{f,1}$, so that a plane-2 longitude $L$ becomes the plane-1 longitude $L - \theta_i$ (Fig. 1a); this is the transport convention used below. In complex notation $c + \mathrm{i}s = 1 + \bar{\zeta}_1 \zeta_2$; dividing by it, as the Möbius map does, gives the exact stereographic coordinate of the orbit-2 pole, used below.

The connection angle $\theta_i$ is the signed area of the spherical triangle with vertices at the inertial pole $\hat{\mathbf{z}}$ and the two orbit poles (Fig. 1a) [35]:

$$\tan\frac{\theta_i}{2} = \frac{\hat{\mathbf{z}} \cdot (\hat{\mathbf{e}}_{w,1} \times \hat{\mathbf{e}}_{w,2})}{1 + \hat{\mathbf{z}} \cdot \hat{\mathbf{e}}_{w,1} + \hat{\mathbf{z}} \cdot \hat{\mathbf{e}}_{w,2} + \hat{\mathbf{e}}_{w,1} \cdot \hat{\mathbf{e}}_{w,2}} = \frac{g_1 g_2 \sin \Delta\Omega}{1 + g_1 g_2 \cos \Delta\Omega}, \qquad g_j = \tan\frac{i_j}{2} \tag{9}$$

Each equinoctial frame is the inertial frame carried along the great circle from $\hat{\mathrm{z}}$ to its pole without twist, that is, by parallel transport. Transporting frame 2 back to plane 1 along the third side closes the loop, and by the Gauss–Bonnet theorem the rotation accumulated around it equals the enclosed area [36, Sec. 4.6]. This means that $\theta_i$ is the holonomy of parallel transport on the inclination sphere, a geometric phase in the sense of Marsden and Ratiu [37, Sec. 1.10].

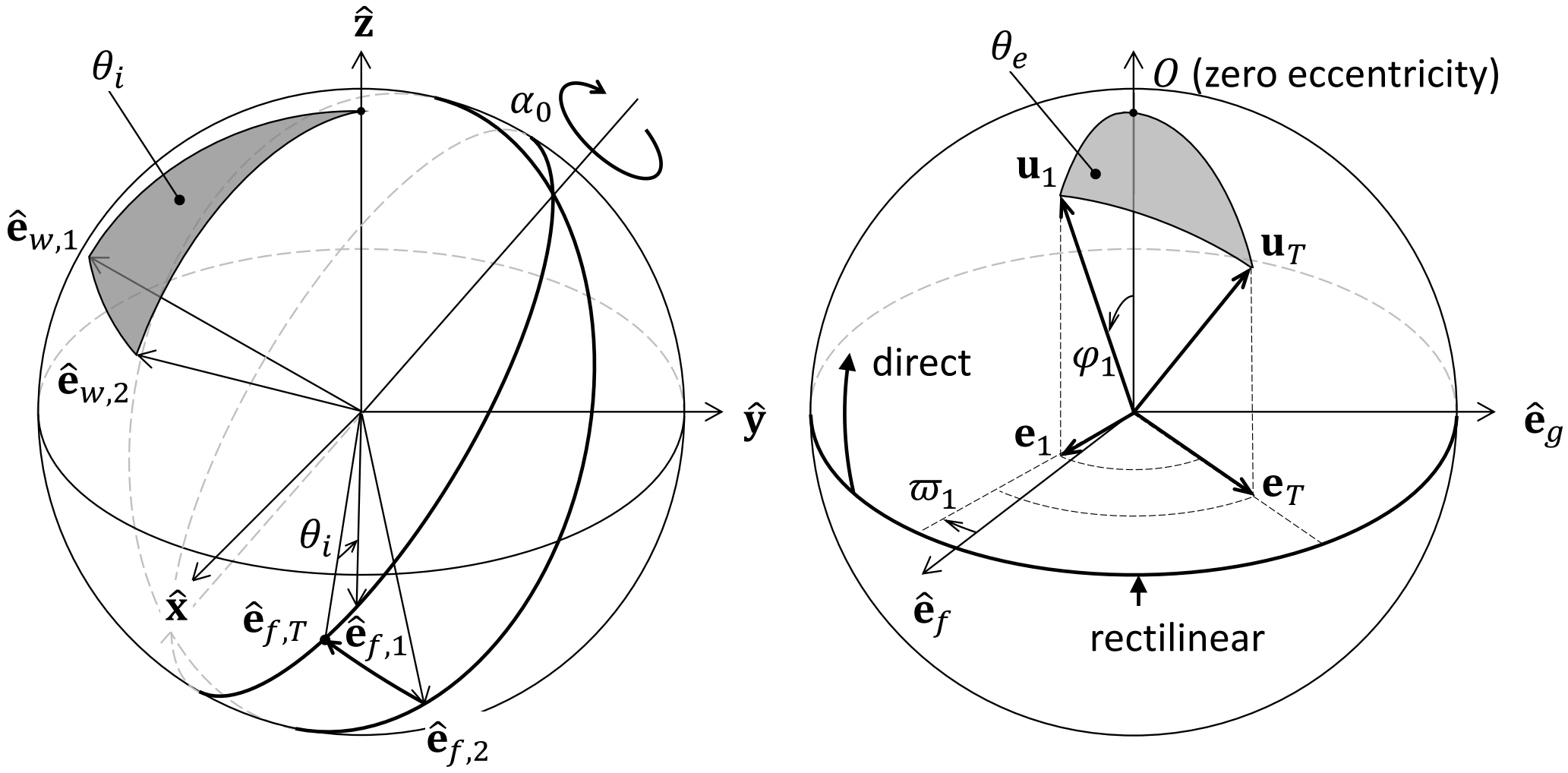

**Fig. 1 a) Inclination sphere and connection angle; b) eccentricity sphere of plane 1.**

The in-plane frame $(\hat{\mathbf{e}}_f, \hat{\mathbf{e}}_g)$ is a tangent frame field on the inclination sphere, and by the hairy-ball theorem no such field is continuous on the whole sphere; any element set that resolves $\mathbf{e}$ in a frame attached to the pole is therefore singular at some pole, here $i = \pi$, as Peterson et al. note for modified Rodrigues parameters [29]. The pole-pair quantity $c + \mathrm{i}s$ vanishes only for antipodal poles, for which the relative node is undefined; this is the only case excluded.

For the relative plane, the pole difference $\zeta_1 - \zeta_2$ is normalized by the pole-pair quantity $c + \mathrm{i}s = 1 + \bar{\zeta}_1\zeta_2$. The complex ratio $\zeta_{12} = (\zeta_1 - \zeta_2)/(1 + \bar{\zeta}_1\zeta_2) = \Delta p + \mathrm{i}\Delta q$ is the negative of the stereographic coordinate of the orbit-2 pole in the equinoctial frame of orbit 1, the image of $\zeta = 0$ under $\mathbf{U}_{12}$. In real form,

$$C_5 = 2S_1\,\Delta p, \qquad C_6 = 2S_1\,\Delta q, \qquad \Delta p = \frac{(p_1-p_2)\,c+(q_2-q_1)\,s}{\mathcal{L}^2}, \qquad \Delta q = \frac{(q_2-q_1)\,c-(p_1-p_2)\,s}{\mathcal{L}^2} \tag{10}$$

In terms of the dihedral angle $\alpha_0$ and the true longitude $L_{\mathrm{rn}}$ of the ascending relative node in the orbit-1 frame,

$$\Delta p = -\tan\frac{\alpha_0}{2}\sin L_{\mathrm{rn}}, \qquad \Delta q = \tan\frac{\alpha_0}{2}\cos L_{\mathrm{rn}} \tag{11}$$

where the ascending relative node is the point at which orbit 2 crosses the orbit-1 plane in the direction of the orbit-1 normal; the normal displacement peaks at $L_i = L_{\mathrm{rn}} + \pi/2$. Hence

$$\tan\frac{\alpha_0}{2} = \sqrt{\Delta p^2 + \Delta q^2}, \qquad L_{\mathrm{rn}} = \tan^{-1}(-C_5,\, C_6) \tag{12}$$

In complex form $\zeta_{12} = \tan(\alpha_0/2)\, e^{\mathrm{i}(L_{\mathrm{rn}}+\pi/2)}$, and $\cos\alpha_0 = (\mathcal{L}^2 - |\zeta_1 - \zeta_2|^2)/(G_1 G_2)$. The pair $(\Delta p, \Delta q)$ is a two-component Rodrigues representation of the principal plane rotation, resolved in the reference equinoctial frame, and it is the finite counterpart of the relative inclination vector of ROE theory. The scaled coordinates $\mathbf{C}_{56}$ have units of length and reduce locally to the linear out-of-plane C-elements.

## D. The Eccentricity Sphere and In-Plane Shape Coordinates

The shape of an orbit is represented on a second sphere, the eccentricity sphere, built in the same way as the inclination sphere. For an orbit in, or transported into, plane 1, the unit vector $\mathbf{u} = (k, h, \eta)$ has polar angle $\varphi$ with $\sin\varphi = e$ and $\cos\varphi = \eta$, and azimuth $\varpi$; its projection onto the $(\hat{\mathbf{e}}_f, \hat{\mathbf{e}}_g)$ plane is the eccentricity vector $\mathbf{e}$, and $\varphi$ is the maximum flight-path angle, reached where $r = a$. Since $e^2 + \eta^2 = 1$, with $\eta$ signed by the sense of the angular momentum, the elliptic orbits of a plane with given energy form this unit sphere [38]. This sphere also appears as the orbit space of the regularized fixed-energy Kepler problem [39]. Fig. 1b shows the eccentricity sphere: the north pole $O$ is the circular orbit, direct orbits fill the northern hemisphere, which is the domain of this paper, orbits with reversed angular momentum the southern hemisphere, and rectilinear orbits the equator. The perifocal frame is the polar-coordinate frame of the eccentricity sphere, singular at its pole as the node frame, with its first axis along the ascending node, is at the pole of the inclination sphere; the equinoctial frame is the choice that is regular at both. Projected stereographically from $(0,0,-1)$, as the inclination sphere is from $-\hat{\mathbf{z}}$, $\mathbf{u}$ has the coordinate

$$\xi = \beta\,(k + \mathrm{i}h), \qquad |\xi| = \tan\frac{\varphi}{2}, \qquad \beta = \frac{1}{1+\eta} \tag{13}$$

the eccentricity counterpart of $\zeta = p - \mathrm{i}q$, whose modulus is $\tan(i/2)$. The inclination sphere, a geometric object that is easy to visualize, is the scaffold for the eccentricity sphere: each statement about the orbit plane orientation in Sec. II.C has a counterpart for the orbit shape (Table 1).

The eccentricity vectors $\mathbf{e}_1$ and $\mathbf{e}_2$ are resolved in equinoctial frames attached to different planes, so their direct difference mixes conic shape with frame orientation. The eccentricity vector of orbit 2 is therefore transported into the plane-1 frame, with the connection angle of Sec. II.C:

$$\begin{bmatrix} k_{\mathrm{T}} \\ h_{\mathrm{T}} \end{bmatrix} = \mathbf{R}(-\theta_i) \begin{bmatrix} k_2 \\ h_2 \end{bmatrix}, \qquad \mathbf{R}(\theta) = \begin{bmatrix} \cos\theta & -\sin\theta \\ \sin\theta & \cos\theta \end{bmatrix} \tag{14}$$

The finite in-plane shape coordinates are

$$\mathbf{C}_{23} = \begin{bmatrix} C_2 \\ C_3 \end{bmatrix} = S_2\,\mathbf{e}_1 - S_1\,\mathbf{e}_{\mathrm{T}}, \qquad C_2 = S_2 k_1 - S_1 k_{\mathrm{T}}, \qquad C_3 = S_2 h_1 - S_1 h_{\mathrm{T}} \tag{15}$$

All coordinates are resolved in the equinoctial frame of orbit 1, like the plane coordinates $\mathbf{C}_{56}$. The pair $(S_2, \mathbf{e}_{\mathrm{T}})$ is the target conic as seen from plane 1, the conic that an in-plane maneuver of the reference spacecraft must reach before the plane change; it is recovered as $\mathbf{e}_{\mathrm{T}} = (S_2\mathbf{e}_1 - \mathbf{C}_{23})/S_1$. For a pure principal rotation of orbit 1 into the plane of orbit 2, $\mathbf{e}_{\mathrm{T}} = \mathbf{e}_1$ and $S_2 = S_1$, so $C_1 = C_2 = C_3 = C_4 = 0$ and the plane displacement is carried entirely by $\mathbf{C}_{56}$.

The apse correction $\theta_e$ used in Sec. II.E is the signed area of the triangle $(O, \mathbf{u}_1, \mathbf{u}_{\mathrm{T}})$ on the eccentricity sphere. In stereographic coordinates $\theta_e = 2\arg(1 + \bar{\xi}_1\xi_{\mathrm{T}})$, the counterpart of $\theta_i = 2\arg(1 + \bar{\zeta}_1\zeta_2)$; in vector form, with $\mathbf{u}_0 = (0,0,1)$ the circular orbit, and in classical form, with $\Delta\tilde{\omega} = \Delta\varpi - \theta_i$ the difference of the arguments of periapsis measured from the relative node (Sec. II.E),

$$
\begin{aligned}
\tan\frac{\theta_e}{2} &= \frac{\mathbf{u}_0\cdot(\mathbf{u}_1\times\mathbf{u}_{\mathrm{T}})}{1+\mathbf{u}_0\cdot\mathbf{u}_1+\mathbf{u}_0\cdot\mathbf{u}_{\mathrm{T}}+\mathbf{u}_1\cdot\mathbf{u}_{\mathrm{T}}} \\
&= \frac{\beta_1\beta_2\,\mathbf{e}_1\times\mathbf{e}_{\mathrm{T}}}{1+\beta_1\beta_2\,\mathbf{e}_1\cdot\mathbf{e}_{\mathrm{T}}} = \frac{\beta_1\beta_2\,e_1e_2\sin\Delta\tilde{\omega}}{1+\beta_1\beta_2\,e_1e_2\cos\Delta\tilde{\omega}}
\end{aligned}
\tag{16}
$$

The first form is the formula of Van Oosterom and Strackee [35]; the second follows with $\mathbf{u} = (k, h, \eta)$. Because $\beta_1\beta_2e_1e_2 < 1$ for elliptic orbits, $\theta_e$ is smooth; it vanishes when either orbit is circular and is $2\pi$-periodic in $\Delta\varpi$.

**Table 1 Inclination sphere and eccentricity sphere**

| Quantity | Inclination sphere (orbit plane) | Eccentricity sphere (orbit shape) |
| --- | --- | --- |
| Point | Orbit pole $\hat{\mathbf{e}}_w$ | $\mathbf{u} = (k, h, \eta)$, in plane 1 |
| Polar angle, azimuth | $i, \Omega - \pi/2$ | $\varphi\ (\sin\varphi = e), \varpi$ |
| Stereographic coordinate | $\zeta = p - \mathrm{i}q$, modulus $\tan(i/2)$ | $\xi = \beta(k + \mathrm{i}h)$, modulus $\tan(\varphi/2)$ |
| Pair quantity | $1 + \bar{\zeta}_1\zeta_2 = c + \mathrm{i}s$ | $1 + \bar{\xi}_1\xi_{\mathrm{T}}$ |
| Reference vertex | Inertial pole $\hat{\mathbf{z}}$ (equatorial orbit) | North pole (circular orbit) |
| Polar-coordinate frame, singular at the reference vertex | Node frame | Perifocal frame |
| Classical angles undefined at the reference vertex | Node-referenced angles ($i = 0$) | Apse-referenced angles ($e = 0$) |
| Geometric term in $d\lambda$ | $(1 - \cos i)\,d\Omega$ | $(1 - \eta)(d\omega + \cos i\,d\Omega)$ |
| Comparison path | Swing (principal rotation) | Great circle $\mathbf{u}_1 \rightarrow \mathbf{u}_{\mathrm{T}}$ |
| Finite form (swept triangle area) | $\theta_i = 2\arg(1 + \bar{\zeta}_1\zeta_2)$ | $\theta_e = 2\arg(1 + \bar{\xi}_1\xi_{\mathrm{T}})$ |

## E. Phase Coordinate

The phase coordinate is built from the principal mean-longitude difference $\Delta\lambda = \lambda_2 - \lambda_1, \Delta\lambda \in [-\pi, \pi)$, which changes not only through along-track motion but also when the plane or the shape of an orbit changes. The Gauss variational equations separate the two effects.

For a velocity change with radial, transverse, and normal components $dv_R$, $dv_T$, and $dv_N$, produced by an impulse or by a perturbing acceleration acting over dt, the Gauss equations [40, Sec. 10.3, pp. 484–490] separate the change of mean longitude, with $\lambda = M + \omega + \Omega$, into a dynamical and a geometric part,

$$
\begin{aligned}
d\lambda &= n\,dt - \frac{2r}{na^2}\,dv_R + d\lambda_{\text{geo}}, \\
d\lambda_{\text{geo}} &= \underbrace{(1-\cos i)\,d\Omega}_{\text{inclination-sphere holonomy} \,\to\, \theta_i} + \underbrace{(1-\eta)\,(d\omega + \cos i\; d\Omega)}_{\text{eccentricity-sphere holonomy} \,\to\, \theta_e} \\
&= \frac{2\eta}{G}\,(q\,dp - p\,dq) + \beta\,(k\,dh - h\,dk)
\end{aligned}
\tag{17}
$$

The dynamical part contains the mean motion and the radial velocity change; the geometric part depends only on how the plane and the shape change, and its equinoctial form is regular for circular and equatorial orbits. A normal impulse rotates the orbit rigidly, so that $d\lambda = (1 - \cos i)d\Omega$ whatever the eccentricity; a transverse impulse at fixed plane gives $d\lambda = (1 - \eta)d\omega$.

Both terms are areas. On a unit sphere, the thin sector between the north pole and a point at polar angle $\varphi$, over an azimuth step $d\vartheta$, has area $(1 - \cos\varphi)d\vartheta$. When the plane changes, $(1 - \cos i)d\Omega$ is the sector on the inclination sphere between $\hat{\mathbf{z}}$ and the orbit pole; when the shape changes, $(1 - \eta)(d\omega + \cos i\,d\Omega)$ is the sector on the eccentricity sphere between the circular orbit and $\mathbf{u}$. The geometric part of the change of $\lambda$ is therefore the signed area swept on the two spheres. Along a great-circle arc the swept area is a spherical triangle, so for the paths used in this paper, the plane swinging from $\hat{\mathbf{e}}_{w,1}$ to $\hat{\mathbf{e}}_{w,2}$ and the shape moving within plane 1 from $\mathbf{u}_1$ to $\mathbf{u}_{\text{T}}$, the geometric change of $\lambda$ is $\theta_i$ and $\theta_e$, in either order, because the swing is a rigid rotation that carries $\mathbf{e}_{\text{T}}$ to $\mathbf{e}_2$. For the swing this recovers the Gauss–Bonnet statement of Sec. II.C from the variational equations.

Subtracting the connection angle gives the frame-corrected phase, which refers both longitudes to the relative node:

$$
\Psi = \Delta\lambda - \theta_i \tag{18}
$$

In classical elements, let $u$ be the argument of latitude of the relative ascending node on an orbit, and $\widetilde{\omega} = \omega - u$ the argument of periapsis measured from that node. Then

$$
\theta_i = (\Omega_2 + u_2) - (\Omega_1 + u_1), \qquad \Psi = (M_2 + \widetilde{\omega}_2) - (M_1 + \widetilde{\omega}_1) \tag{19}
$$

so $\Psi$ is the difference of the mean arguments of latitude measured from the relative node. It contains no eccentricity, is defined for every orbit pair, and is unchanged by a pure plane rotation and by a relative-node maneuver.

The phase coordinate removes the apse correction $\theta_e$ as well, which gives the dynamic phase $\Phi$:

$$
\Phi = \Psi - \theta_e \tag{20}
$$

The apse correction is determined by the requirement that transverse and normal impulses leave the phase unchanged to first order, which fixes its first variation uniquely; this is the defining property of the modified relative mean longitude of Riggi and D’Amico [41]. Great circles are the natural comparison paths, and they reduce to the straight-line change $\delta\mathbf{e}$ of linear theory. The area form also makes $\Phi$ exactly antisymmetric under exchange of the orbits (Sec. II.G).

In the sense of Marsden and Ratiu [37], the change of phase splits into a geometric phase $\theta_i + \theta_e$, which depends only on the path in plane and shape, and the dynamic phase $\Phi$. To first order,

$$\Psi \;\rightarrow\; \delta M + \delta\omega + \cos i\, \delta\Omega = \delta\lambda, \qquad \Phi \;\rightarrow\; \delta M + \eta\,(\delta\omega + \cos i\, \delta\Omega) = \delta\lambda_e \tag{21}$$

the relative mean longitude of D’Amico and Montenbruck [9] and the modified relative mean longitude [41]. These references, and Takubo and D’Amico [25], define them with finite element differences and the chief inclination, so that the connection angle enters in its first-order form $(1 - \cos i)\Delta\Omega$. Since $\Delta\lambda = \Delta M + \Delta\omega + \Delta\Omega$ exactly,

$$\Psi = \Delta M + \Delta\omega + (\Delta\Omega - \theta_i) \tag{22}$$

so the finite counterpart of $\cos i\, \Delta\Omega$ is $\Delta\Omega - \theta_i$. The first-order forms agree with $\Psi$ and $\Phi$ for small separations, but at finite $\Delta\Omega$ they are not $2\pi$-periodic; the $\eta$-weighted term $\eta\Delta\omega$ is likewise of first order, and its finite counterpart is the apse correction.

To give $C_4$ units of distance, $\Phi$ is scaled by $a_1/\eta_1$:

$$C_4 = \frac{a_1}{\eta_1}\, \Phi \tag{23}$$

All coordinates except $C_4$ are constants of the Keplerian motion: $\theta_i$ and $\theta_e$ are constant, so $C_4$ changes only through $\Delta\lambda$. For coordinates given at an epoch at which spacecraft 1 has mean longitude $\lambda_{1,0}$,

$$C_4(\lambda_1) = C_{4,0} + \frac{a_1}{\eta_1}\left(\frac{n_2}{n_1} - 1\right)(\lambda_1 - \lambda_{1,0}), \qquad \frac{n_2}{n_1} - 1 \simeq -\frac{3}{2}\frac{\delta a}{a_1}, \qquad \delta a = \frac{(1+e^2)\,C_1 - 2\,(kC_2 + hC_3)}{\eta^4} \tag{24}$$

the first relation being exact and the second first-order. The semimajor-axis difference drives $C_4$ linearly in $\lambda_1$, which is the coupling of the pair $(C_1, C_4)$ of Sec. II.B and the along-track drift of the velocity-frame position (Sec. IV.A); it vanishes for the drift-free orbits of Sec. V.

## F. Forward and Inverse Transformations

Collecting the definitions, the forward map is $\mathbf{C} = \mathcal{C}(\mathbf{E}_1, \mathbf{E}_2)$ with

$$
\begin{array}{llll}
C_1 & = S_2 - S_1, & C_4 & = \frac{a_1}{\eta_1}[\Delta\lambda - \theta_i - \theta_e], \\
C_2 & = S_2 k_1 - S_1 k_{\mathrm{T}}, & C_5 & = 2S_1[(p_1 - p_2)c + (q_2 - q_1)s]/\mathcal{L}^2, \\
C_3 & = S_2 h_1 - S_1 h_{\mathrm{T}}, & C_6 & = 2S_1[(q_2 - q_1)c - (p_1 - p_2)s]/\mathcal{L}^2
\end{array}
\tag{25}
$$

$C_1 = S_2 - S_1$ is the relative semi-latus rectum. The semi-latus rectum scales the plane and shape coordinates, which makes the representation reference-dependent, as expected for a directed coordinate system.

Given $\mathbf{E}_1$ and $\mathbf{C}$, the secondary orbit is recovered in closed form. With $\Delta p = C_5/(2S_1)$ and $\Delta q = C_6/(2S_1)$, the target plane follows from the inverse Möbius map of frame 1, $\zeta_2 = (\zeta_1 - \zeta_{12})/(1 + \bar{\zeta}_1\zeta_{12})$, with $\zeta_{12} = \Delta p + \mathrm{i}\Delta q$; since a Möbius map is a bijection of the sphere, the reconstruction is unique. In real form, define

$$
x = q_1\Delta q - p_1\Delta p, \qquad y = q_1\Delta p + p_1\Delta q, \qquad \mathcal{D} = (1 - x)^2 + y^2 \tag{26}
$$

Then

$$
S_2 = S_1 + C_1, \qquad p_2 = \frac{(p_1 - \Delta p)(1 - x) - (q_1 + \Delta q)y}{\mathcal{D}}, \qquad q_2 = \frac{(q_1 + \Delta q)(1 - x) + (p_1 - \Delta p)y}{\mathcal{D}} \tag{27}
$$

Since $c + \mathrm{i}s = G_1/(1 + \bar{\zeta}_1\zeta_{12})$, the connection angle follows without reconstructing $c$ and $s$:

$$
\theta_i = -2\tan^{-1}(y, 1 - x), \qquad \cos\theta_i = \frac{(1 - x)^2 - y^2}{\mathcal{D}}, \qquad \sin\theta_i = \frac{-2y(1 - x)}{\mathcal{D}} \tag{28}
$$

The full angle, which may exceed $\pi$ in magnitude, must be retained because $\theta_i$ enters $C_4$ directly. The target conic in plane 1 and the eccentricity vector of orbit 2 then follow as

$$
k_{\mathrm{T}} = \frac{S_2 k_1 - C_2}{S_1}, \qquad h_{\mathrm{T}} = \frac{S_2 h_1 - C_3}{S_1}, \qquad \begin{bmatrix} k_2 \\ h_2 \end{bmatrix} = \mathbf{R}(\theta_i) \begin{bmatrix} k_{\mathrm{T}} \\ h_{\mathrm{T}} \end{bmatrix}, \qquad a_2 = \frac{S_2}{1 - h_2^2 - k_2^2} \tag{29}
$$

Finally, the phase is inverted explicitly:

$$
\lambda_2 = \lambda_1 + \frac{\eta_1}{a_1} C_4 + \theta_i + \theta_e \tag{30}
$$

with $\theta_e$ evaluated from $\mathbf{e}_1$ and $\mathbf{e}_{\mathrm{T}}$. This establishes the exact inverse map $(\mathbf{E}_1, \mathbf{C}) \to \mathbf{E}_2$.

The transformation requires $S_1, S_2 > 0$ and $h_j^2 + k_j^2 < 1$. The relative-plane coordinates are defined for every pair of planes except antipodal poles ($\alpha_0 = \pi$), where $c + \mathrm{i}s = 0$ and the relative node is undefined. $\mathcal{D} = 0$ only for a target inclination of 180°, where the equinoctial elements of orbit 2 are themselves undefined.

## G. Choice of Reference Orbit

The coordinates are defined for an ordered pair: orbit 1 is the reference, and $\mathbf{C}$ describes orbit 2 relative to it. Exchanging the roles gives the coordinates $\hat{\mathbf{C}} = \mathcal{C}(\mathbf{E}_2, \mathbf{E}_1)$, resolved in the frame of orbit 2. They follow from $\mathbf{C}$ by

$$
\begin{aligned}
&\hat{\theta}_i = -\theta_i, \qquad \hat{C}_1 = -C_1, \qquad \hat{\mathbf{C}}_{23} = -\mathbf{R}(\theta_i)\,\mathbf{C}_{23}, \qquad \hat{\mathbf{C}}_{56} = -\tfrac{S_2}{S_1}\,\mathbf{R}(\theta_i)\,\mathbf{C}_{56}, \\
&\hat{C}_4 = -\tfrac{a_2\eta_1}{a_1\eta_2}\,C_4
\end{aligned}
\tag{31}
$$

All orbit-2 quantities on the right follow from orbit 1 and $\mathbf{C}$. $\hat{C}_4$ is defined modulo $2\pi a_2/\eta_2$. In linear theory the choice of reference changes only the sign of the coordinates; at finite separation it also introduces the rotation by $\theta_i$ and the scale factors $S_2/S_1$ and $a_2\eta_1/(a_1\eta_2)$, which is why the reference is stated explicitly here.

Neither choice is preferred mathematically. For relative motion, trajectory safety, and sensing, the target is the natural reference: keep-out zones, approach corridors, and sensor geometry are defined around it; it usually does not maneuver, so its orbit stays Keplerian and the coordinates change only through the chaser’s impulses; and several chasers, or a sequence of maneuvers, share it. Secs. IV.A and V therefore take the target as orbit 1, as in Ref. [15]. For maneuver design, the departure orbit is the natural reference when the departure point is specified, and the target when the arrival point is specified (Sec. III.B). Sec. III takes orbit 1 as the maneuvering spacecraft; the relations above convert between the two conventions.

## III. Nonlinear Maneuver Framework

The C-elements were introduced through the linear cotangential transfer and the safe-orbit definitions of Ref. [15], and the finite coordinates were developed to generalize the linear cotangential and out-of-plane maneuvers to finite separations. Ref. [15] already gives the nonlinear cotangential transfer, with finite $C_1$, $C_2$, and $C_3$, for coplanar orbits in apse-referenced elements. This section extends it in three ways. First, the crossing condition and the cotangential transfer are posed in equinoctial elements and in the plane of orbit 1, with the target conic $(S_2, \mathbf{e}_{\mathrm{T}})$ of Sec. II.D, so that they hold for circular and equatorial orbits and for non-coplanar orbits, whose plane change is left to the relative-node maneuver. Second, the maneuvers that Ref. [15] gives in linear form become exact: the crossing maneuver, with a closest-approach burn when the orbits do not intersect, and the relative-node maneuver, expressed directly in $\mathbf{C}_{56}$. Third, the cotangential transfer diagram of Ref. [15] is identified with the relative hodograph, which interprets the transfer and the crossing maneuver together. Throughout, orbit 1 is the maneuvering spacecraft and orbit 2 the target (Sec. II.G).

## A. Crossing and Transfer Polynomials

With $L$ the true longitude in the plane-1 frame, the conics are $r = S/\rho(L)$ (Sec. II.A), with $S_1$ and $\rho_1$ for the reference conic and $S_2$ and $\rho_{\mathrm{T}}$ for the transported target conic. The conics meet where $r_1 = r_2$, that is, where $S_2\rho_1 = S_1\rho_{\mathrm{T}}$. Collecting terms gives the transfer and crossing polynomials

$$P_1(L) = C_1 + C_2 \cos L + C_3 \sin L = S_2\rho_1 - S_1\rho_{\mathrm{T}}, \qquad P_2(L) = C_2 \sin L - C_3 \cos L = -\frac{dP_1}{dL} \tag{32}$$

$P_1$ is not the radial separation itself, but it has the sign of $r_2 - r_1$ and vanishes exactly where the conics intersect; the same expression compares the reference conic with the target conic in plane 1 for non-coplanar pairs as well. With $C_e = |\mathbf{C}_{23}|$ and $L_e = \tan^{-1}(C_3, C_2)$, $P_1(L) = C_1 + C_e \cos(L - L_e)$, and the crossing longitudes are

$$|C_1| \leq C_e, \qquad L_{x,\pm} = L_e \pm \arccos\left(-\frac{C_1}{C_e}\right), \qquad L_{x,\pm} \in [0, 2\pi) \tag{33}$$

$|C_1| > C_e$ means no in-plane intersection, $|C_1| = C_e$ a single tangency, and $|C_1| < C_e$ two intersections. The case $C_1 = C_2 = C_3 = 0$ means identical transported conics, although the absolute orbits may still differ in plane or phase. Three consequences follow. The singular departure points of the cotangential transfer coincide with orbit intersections. Passive-safety screening can be carried out in coordinate space without Cartesian trajectories. In addition, the condition classifies the topology of the orbit pair: intersecting, tangent, or disjoint. These are the polynomials of the linear theory [15], evaluated with the finite coordinates.

## B. Cotangential Transfer

Given the reference orbit, the target orbit, and the current true longitude $L_1$ of orbit 1, the cotangential transfer is the reference-plane conic, tangent to the reference conic at $L_1$ and to the target conic at $L_2 = L_1 + \Delta L$, with the transfer angle $\Delta L$ measured in the direction of motion. At the tangency points, the radii and flight-path angles are those of the reference conic at $L_1$ and of the transported target conic at $L_2$; Battin’s relation between the flight-path angles at the ends of a conic arc [40, pp. 239–240], with $\rho_{\mathrm{T}}$ and $\sigma_{\mathrm{T}}$ carried from $L_2$ to $L_1$ by a rotation through $\Delta L$, then gives the exact relation [15]:

$$\begin{gathered} P_1(L_1) \sin \Delta L = P_2(L_1)\,(1 - \cos \Delta L) \quad \Leftrightarrow \quad \tan\frac{\Delta L}{2} = \frac{P_1(L_1)}{P_2(L_1)}, \\ \Delta L = 2 \tan^{-1}\{P_1(L_1),\, P_2(L_1)\}, \Delta L \in [0, 2\pi) \end{gathered} \tag{34}$$

The two-argument form covers $P_2(L_1) = 0$ ($\Delta L = \pi$). If $P_1(L_1) = 0$, the departure point is already an intersection, and the crossing maneuver is the direct construction. The angle depends only on $C_1$, $C_2$, $C_3$, and $L_1$, and the relation has the form of the linear transfer-angle equation of Sec. IV.D; the nonlinearity is absorbed into the finite coordinates.

When the arrival point is specified instead, the same closed form applies with the target as reference: the conic tangent to the target at a given point is unique, so the backward transfer is the forward one. With $\hat{\mathbf{C}} = \mathcal{C}(\mathbf{E}_2, \mathbf{E}_1)$ from Sec. II.G and the arrival longitude $L_2$ in the orbit-2 frame,

$$
\begin{aligned}
\Delta L &= 2\pi - 2\tan^{-1}\{\hat{P}_1(L_2),\ \hat{P}_2(L_2)\}, \\
\hat{P}_1 &= \hat{C}_1 + \hat{C}_2 \cos L_2 + \hat{C}_3 \sin L_2, \\
\hat{P}_2 &= \hat{C}_2 \sin L_2 - \hat{C}_3 \cos L_2
\end{aligned}
\tag{35}
$$

and the departure point lies at $L_2 - \Delta L$ on the conic of orbit 1 transported into plane 2. This is the closed-form cotangent transfer of Zhang et al. [16], who solved the fixed-arrival problem that Thompson et al. [42] treated by a one-dimensional root search, with existence conditions, a positive semi-latus rectum and a negative energy, that can be violated only when the orbits intersect; Ref. [17] adds the minimum-fuel version with a flight-time constraint. In the present coordinates the two forms follow from each other by exchanging the reference orbit, remain regular for circular and equatorial orbits, and extend to non-coplanar orbits through the relative-node maneuver, which precedes a fixed-arrival transfer because that transfer lies in plane 2.

The transfer conic follows from the departure and arrival points. At departure the radius and flight-path angle are $r_1 = S_1/\rho_1(L_1)$ and $\tan\gamma_1 = \sigma_1(L_1)/\rho_1(L_1)$; at arrival $r_2 = S_2/\rho_{\mathrm{T}}(L_2)$. The semi-latus rectum of the conic through both points, tangent to the reference conic at departure, is

$$
S_t = \frac{r_1 r_2 (1 - \cos \Delta L) \cos \gamma_1}{r_1 \cos \gamma_1 - r_2 \cos(\Delta L + \gamma_1)}
\tag{36}
$$

Its eccentricity components follow from the departure geometry,

$$
k_t = \left(\frac{S_t}{r_1} - 1\right) \cos L_1 + \frac{S_t}{r_1} \tan \gamma_1 \sin L_1, \qquad h_t = \left(\frac{S_t}{r_1} - 1\right) \sin L_1 - \frac{S_t}{r_1} \tan \gamma_1 \cos L_1
\tag{37}
$$

with $a_t = S_t/(1 - h_t^2 - k_t^2)$, plane $(p_1, q_1)$ and the mean longitude $\lambda_{t,1}$ at departure, obtained from $L_1$ with $(h_t, k_t)$ through the eccentric longitude, $\mathbf{E}_t = [a_t \quad \lambda_{t,1} \quad h_t \quad k_t \quad p_1 \quad q_1]^{\mathrm{T}}$. The solution is admissible when $S_t > 0$ and $h_t^2 + k_t^2 < 1$ [16].

For the velocity increments, the boundary and transfer speeds are

$$v_j = \sqrt{\mu\left(\frac{2}{r_j} - \frac{1}{a_j}\right)}, \qquad v_{tj} = \sqrt{\mu\left(\frac{2}{r_j} - \frac{1}{a_t}\right)}, \qquad \Delta V_1 = v_{t1} - v_1, \qquad \Delta V_2 = v_2 - v_{t2} \tag{38}$$

The vectors are expressed in the equinoctial frame of orbit 1 (Sec. II.A). The reference departure velocity $\mathbf{v}_1$ and the transported target arrival velocity $\mathbf{v}_{2\parallel}$ both have the form

$$\mathbf{v} = w\left[-(h + \sin L)\,\hat{\mathbf{e}}_f + (k + \cos L)\,\hat{\mathbf{e}}_g\right] \tag{39}$$

with $w_1$, $k_1$, $h_1$ at $L_1$ for $\mathbf{v}_1$ and $w_2$, $k_{\mathrm{T}}$, $h_{\mathrm{T}}$ at $L_2$ for $\mathbf{v}_{2\parallel}$, the in-plane target velocity, which differs from the inertial velocity of orbit 2 when the planes differ. Then $\Delta\mathbf{v}_1 = \mathbf{v}_{t,1} - \mathbf{v}_1$ and $\Delta\mathbf{v}_2 = \mathbf{v}_{2\parallel} - \mathbf{v}_{t,2}$; because the impulses are tangential, the transfer velocities can also be obtained by scaling the boundary velocity directions by $v_{t,1}/v_1$ and $v_{t,2}/v_2$, which avoids the singularity of chord-based expressions at $\Delta L = \pi$. The transfer time is $t_2 = [\lambda_t(L_2) - \lambda_t(L_1)]/n_t$, with $n_t = \sqrt{\mu/a_t^3}$ and the longitude difference unwrapped consistently with the positive transfer angle. The transfer brings $C_1$, $C_2$, and $C_3$ to their target values and scales $C_5$ and $C_6$ by $S_2/S_1$; $C_4$ is not controlled, but follows from the departure longitude and the transfer time, as in the linear transfer (Sec. IV.D).

## C. Crossing Maneuver

At a crossing longitude $L_{\mathrm{x}}$, $P_1(L_{\mathrm{x}}) = 0$ and the in-plane radii coincide. If the absolute planes also coincide, the two orbits share an inertial position and a single exact impulse transforms orbit 1 into orbit 2. With $\rho_{j,\mathrm{x}}$ and $\sigma_{j,\mathrm{x}}$ the values of $\rho_j$ and $\sigma_j$ at $L_{\mathrm{x}}$ (Sec. II.A), in the common radial–transverse frame with unit vectors $\hat{\mathbf{e}}_r$ and $\hat{\mathbf{e}}_t$,

$$\Delta\mathbf{v}_{\mathrm{x}} = \left[w_2\,\sigma_{2,\mathrm{x}} - w_1\,\sigma_{1,\mathrm{x}}\right]\hat{\mathbf{e}}_r + \left[w_2\,\rho_{2,\mathrm{x}} - w_1\,\rho_{1,\mathrm{x}}\right]\hat{\mathbf{e}}_t \tag{40}$$

When the planes differ, $P_1(L_{\mathrm{x}}) = 0$ identifies an intersection of the transported in-plane conics, not a common inertial position. The crossing impulse is then an in-plane operation within a combined sequence that also treats $\mathbf{C}_{56}$, for example through the relative-node maneuver. At the tangent case $|C_1| = C_e$ the conics share the local flight-path angle and the crossing impulse is cotangential.

When $|C_1| > C_e$ the transported conics do not intersect, and the crossing maneuver is replaced by a single burn at the point of closest approach that removes the drift with respect to the target. The closest point is the extremum of $P_1$ nearest zero,

$$L^* = L_e + \pi \;\; (C_1 > 0), \qquad L^* = L_e \;\; (C_1 < 0), \qquad P_2(L^*) = 0, \qquad |P_1(L^*)| = |C_1| - C_e \tag{41}$$

where the difference of the reciprocal radii, $P_1/(S_1S_2)$, is smallest; the minimum of the radial distance differs from it at second order. A burn along the velocity is the smallest impulse that changes the energy, and it removes the drift exactly when it sets $a_1 = a_2$:

$$f^2 = \frac{2/r^*-1/a_2}{2/r^*-1/a_1}, \qquad \Delta\mathbf{v} = (f-1)\,v_1\,\hat{\mathbf{v}}, \qquad r^* = \frac{S_1}{\rho_1(L^*)}, \qquad v_1 = w_1\kappa_1(L^*) \tag{42}$$

Since the position is unchanged and the velocity is scaled by $f$, the new orbit and its coordinates follow in closed form:

$$\begin{aligned} &S_1^+ = f^2S_1, \qquad \mathbf{e}_1^+ = f^2\mathbf{e}_1 + (f^2-1)\,\hat{\mathbf{r}}(L^*), \qquad C_1^+ = S_2 - f^2S_1, \\ &\mathbf{C}_{23}^+ = f^2\mathbf{C}_{23} + (f^2-1)\,S_2\,\hat{\mathbf{r}}(L^*), \qquad \mathbf{C}_{56}^+ = f^2\mathbf{C}_{56} \end{aligned} \tag{43}$$

where the superscript + indicates the post-burn state and $P_1^+(L^*) = f^2P_1(L^*)$, consistent with the unchanged position. $C_4$ is constant after the burn because the mean motions are equal. In the linear limit the burn is the velocity-parallel impulse $\Delta V \approx -\mu\delta a/(2a^2v)$ of the drift adjustment and of the non-drifting transfer (Secs. IV.B and IV.C).

## D. Hodograph Interpretation

The cotangential transfer and the crossing maneuvers are closely tied to the hodograph, the circular locus of the velocity vector [43]: in the relative hodograph, crossing and tangency become simple conditions. Thompson et al. [42] constructed tangent, cotangent, and co-elliptic transfers in the modified hodograph of Altman [43], whose parameters also underlie the Unified State Model [44]. In this section $h$ denotes the angular momentum per unit mass, $h = \sqrt{\mu S}$, not the equinoctial variable. In the equinoctial frame,

$$\mathbf{v} = w\,\mathbf{R}(\pi/2)[\mathbf{e} + \hat{\mathbf{r}}(L)], \qquad w = \frac{\mu}{h} \tag{44}$$

so the hodograph has radius $w$, the speed scale of Sec. II.A, and center $\mathbf{c} = w\mathbf{R}(\pi/2)\mathbf{e}$, the eccentricity vector scaled by $w$ and turned through 90°. The normalized hodograph $\mathbf{v}/h = \mathbf{R}(\pi/2)\,(\mathbf{e} + \hat{\mathbf{r}})/S$ is Altman’s modified hodograph [42, 43] divided by $\mu$. For two orbits, with the eccentricity vector of orbit 2 transported into plane 1 and both hodographs evaluated at a common plane-1 longitude L,

$$\begin{aligned} \frac{\mathbf{v}_1}{h_1} - \frac{\mathbf{v}_2}{h_2} &= \mathbf{R}\left(\frac{\pi}{2}\right)\left[\frac{\mathbf{e}_1}{S_1} - \frac{\mathbf{e}_\mathrm{T}}{S_2} + \left(\frac{1}{S_1} - \frac{1}{S_2}\right)\hat{\mathbf{r}}(L)\right] \\ &= \frac{1}{S_1S_2}\mathbf{R}\left(\frac{\pi}{2}\right)[\mathbf{C}_{23} + C_1\,\hat{\mathbf{r}}(L)] = \frac{1}{S_1S_2}[P_1(L)\,\hat{\mathbf{t}}(L) + P_2(L)\,\hat{\mathbf{r}}(L)] \end{aligned} \tag{45}$$

The relative hodograph is the difference of the two normalized hodographs: each orbit contributes only its own radius $1/S$ and center $\mathbf{e}/S$, $C_1$ is the scaled difference of the radii and $\mathbf{C}_{23}$ the scaled difference of the centers, and the transverse and radial components are the polynomials $P_1$ and $P_2$ of Sec. III.A. Dividing $C_1$, $C_2$, and $C_3$ by $S_1S_2$ gives this normalized relative hodograph, in which the two orbits are completely decoupled; the coordinates keep the scaling by the semi-latus recta because it gives them units of length and makes them reduce to the linear C-elements. In rotating components (Fig. 2, right) the relative hodograph is the circle of radius $C_e$ centered at $(P_2, P_1) = (0, C_1)$, the cotangential transfer diagram of Ref. [15]: the point at $L = 0$ has the coordinates $(-C_3, C_1 + C_2)$, the point at true longitude $L$ lies at the angle $L - L_e$, reached by clockwise rotation, and the crossings are where $P_1 = 0$. Since Eq. (45) is exact, the diagram also describes the finite cotangential transfer, and in normalized form the correspondence is exact. With the target at the origin, the circle of the transfer orbit reaches the origin at $L_2$, where the transfer is tangent to the target orbit, and at $L_1$ the normalized circles of the initial and the transfer orbit meet, since a tangential impulse scales velocity and angular momentum alike and leaves $\mathbf{v}/h$ unchanged. In the scaled coordinates the two points at $L_1$ lie on one ray from the origin, at distances in the ratio $S_t/S_1$, which tends to 1 in the linear limit of Ref. [15].

Energy and drift also read directly from the hodograph (Fig. 2, left). With $|\mathbf{c}| = ew$ and radius $w$, the orbital energy is $-\mu/(2a) = (|\mathbf{c}|^2 - w^2)/2 = -v_c^2/2$, with $v_c = \sqrt{\mu/a}$ the circular speed, so drift-free orbits have equal $|\mathbf{c}|^2 - w^2$. The hodograph crosses the circle of radius $v_c$ where $r = a$; there the velocity is perpendicular to $\mathbf{c}$ and makes the maximum flight-path angle $\varphi$ with the transverse direction.

Dot products of the hodograph centers govern energy and drift, and their cross product governs phase; to first order $\theta_e$ is proportional to the area of the flat triangle formed by the velocity origin, $\mathbf{c}_1$ and $\mathbf{c}_{\mathrm{T}}$ in Fig. 2.

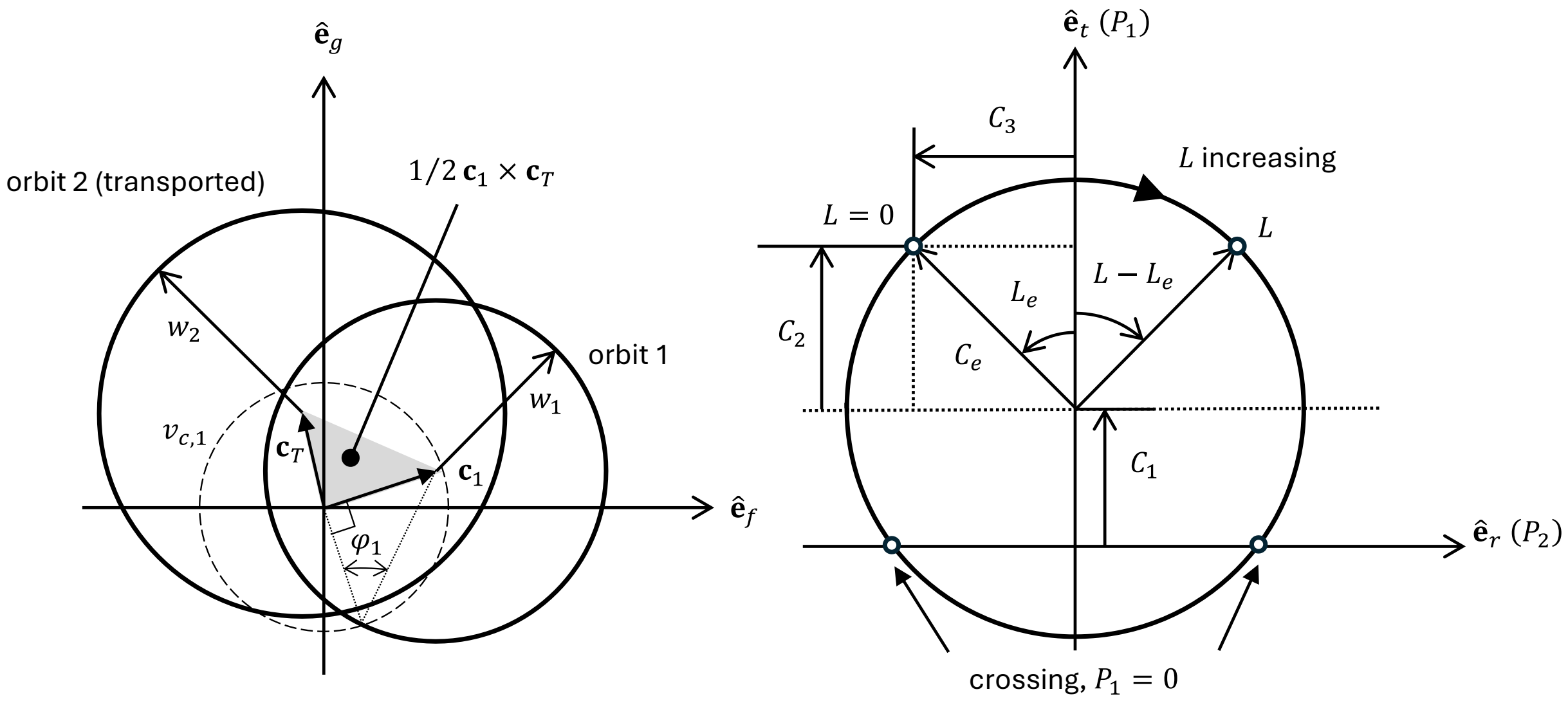

**Fig. 2 Hodographs of the two orbits (left) and relative hodograph (right).**

## E. Relative-Node Maneuver

The complementary out-of-plane problem is governed by $\mathbf{C}_{56}$. The maneuver transfers the spacecraft from the reference plane to the target plane at either relative node, where the position lies in both planes, by rotating the transverse velocity about the radial direction; the two candidates differ only in the sign of the normal velocity component.

With $\Delta p = C_5/(2S_1)$, $\Delta q = C_6/(2S_1)$ and $g = \sqrt{\Delta p^2 + \Delta q^2} = \tan(\alpha_0/2)$ from Sec. II.C, the trigonometric functions of the dihedral angle are rational in $g$:

$$\sin \alpha_0 = \frac{2g}{1+g^2}, \qquad 1 - \cos \alpha_0 = \frac{2g^2}{1+g^2}, \qquad \sin \frac{\alpha_0}{2} = \frac{g}{\sqrt{1+g^2}} \tag{46}$$

The same rotation angle applies at both nodes, with no branch selection. Equivalently, $(p', q') = g(\sin L_{\mathrm{rn}}, \cos L_{\mathrm{rn}})$ are the plane variables of orbit 2 in the frame of orbit 1, with $\alpha_0$ as inclination and $L_{\mathrm{rn}}$ as node, and $(\Delta p, \Delta q) = (-p', q')$; the reflected sign makes $\mathbf{C}_{56}$ point at the maximum normal displacement.

The node directions follow directly from $C_5$ and $C_6$, without reconstructing $p_2, q_2$. The ascending relative node lies on orbit 1 at true longitude

$$L_{1,\mathrm{rn}}^{\mathrm{asc}} = L_{\mathrm{rn}} = \tan^{-1}(-C_5,\ C_6), \qquad L_{1,\mathrm{rn}}^{\mathrm{desc}} = L_{\mathrm{rn}} + \pi \tag{47}$$

Orbit-1 node longitudes are shifted into $[L_1, L_1 + 2\pi)$, with $L_1$ the current true longitude; for $\Delta p = \Delta q = 0$ the node is undefined.

The maneuver drives the relative-plane displacement $(\Delta p, \Delta q)$ to the origin. The transverse speed at the node is $v_\theta = w_1 \rho_1$, with $\rho_1$ evaluated at $L_{1,\mathrm{rn}}$, and $\hat{\mathbf{e}}_r$, $\hat{\mathbf{e}}_t$, and $\hat{\mathbf{e}}_n$ are the radial, transverse, and normal directions at the node. Rotating the transverse velocity about $\hat{\mathbf{e}}_r$ through $\alpha_0$, in the sense that carries the orbit-1 plane onto the orbit-2 plane, gives

$$\Delta \mathbf{v} = v_\theta [\pm \sin \alpha_0 \, \hat{\mathbf{e}}_n - (1 - \cos \alpha_0) \, \hat{\mathbf{e}}_t], \qquad \Delta V = 2 v_\theta \sin \frac{\alpha_0}{2} = \frac{2 v_\theta \, g}{\sqrt{1+g^2}}, \qquad \Delta \mathbf{v} \cdot \hat{\mathbf{e}}_r = 0 \tag{48}$$

with the upper sign at the ascending and the lower at the descending node. The normal component produces the plane change, and the transverse component preserves the transverse speed. Since the rotation angle is the same at both nodes, the cheaper single impulse is at the node with the smaller transverse speed. Lang [45] showed for small plane changes in an elliptic orbit that a two-impulse plane change can be cheaper; neither is always superior, the boundary depending on the eccentricity and the true anomaly at the intersection.

The maneuver is the principal rotation of orbit 1 about the relative-node line, so it preserves the conic size and shape: $a_{\mathrm{rn}} = a_1$, $S_{\mathrm{rn}} = S_1$, and the plane becomes $(p_2, q_2)$. The eccentricity vector is transported with the connection angle $\theta_i$:

$$k_{\mathrm{rn}} = k_1 \cos \theta_i - h_1 \sin \theta_i, \qquad h_{\mathrm{rn}} = k_1 \sin \theta_i + h_1 \cos \theta_i \tag{49}$$

The node true longitude on orbit 2, which by the transport convention of Sec. II.C exceeds that on orbit 1 by the connection angle, is converted to mean longitude with $(h_{\mathrm{rn}}, k_{\mathrm{rn}})$, giving $\mathbf{E}_{\mathrm{rn}} = [a_1 \quad \lambda_{2,\mathrm{rn}} \quad h_{\mathrm{rn}} \quad k_{\mathrm{rn}} \quad p_2 \quad q_2]^{\mathrm{T}}$; both nodes yield the same conic but different positions and times. Equivalently, the maneuver sets $\mathbf{C}_{56}$ to zero, leaves $C_1$ and $C_4$ unchanged, and rotates the shape vector into the frame of plane 2, $\mathbf{C}'_{23} = \mathbf{R}(\theta_i)\mathbf{C}_{23}$, which preserves $C_e$.

The plane change can also be split into two burns, of which Lang [45] derived the optimal small-angle version. The two rotations then do not compose to the principal rotation: they leave a second-order twist of the apse line and the mean longitude about the pole, about $20''$ for $\alpha_0 = 1°$, which a subsequent in-plane maneuver can remove.

# IV. Linear Maneuver Framework

In the infinitesimal limit the finite coordinates reduce to the linear C-elements of Refs. [15, 18], collected with their applications in Ref. [46, Chaps. 2 and 3]. Linearizing the forward map about coincident orbits, $\mathbf{E}_2 = \mathbf{E}_1 = \mathbf{E} = [a \quad \lambda \quad h \quad k \quad p \quad q]^{\mathrm{T}}$, for a variation $\delta\mathbf{E} = [\delta a \quad \delta\lambda \quad \delta h \quad \delta k \quad \delta p \quad \delta q]^{\mathrm{T}}$ of the secondary orbit,

$$\delta\mathbf{C} = \mathbf{J}\,\delta\mathbf{E}, \qquad \mathbf{J} = \left.\frac{\partial\mathbf{C}}{\partial\mathbf{E}_2}\right|_{\mathbf{E}_2=\mathbf{E}_1}, \qquad \delta\mathbf{E} = \mathbf{J}^{-1}\,\delta\mathbf{C} \tag{50}$$

Both matrices follow in factored form from the first variations. At coincident orbits $c = \mathcal{L} = G$ and $s = 0$, and the two phase corrections linearize to

$$\delta\theta_i = \frac{2}{G}\,(q\,\delta p - p\,\delta q), \qquad \delta\theta_e = \beta\,(k\,\delta h - h\,\delta k) - \beta e^2\,\delta\theta_i \tag{51}$$

The first variations are

$$\begin{aligned}
\delta C_1 &= \eta^2\,\delta a - 2ah\,\delta h - 2ak\,\delta k, & \delta C_4 &= \frac{a}{\eta}(\delta\lambda - \delta\theta_i - \delta\theta_e), \\
\delta C_2 &= k\,\delta C_1 - S\,\delta k - Sh\,\delta\theta_i, & \delta C_5 &= -\frac{2S}{G}\,\delta p, \\
\delta C_3 &= h\,\delta C_1 - S\,\delta h + Sk\,\delta\theta_i, & \delta C_6 &= \frac{2S}{G}\,\delta q
\end{aligned} \tag{52}$$

Thus $C_1$ reduces to the differential semi-latus rectum. The terms in $\delta\theta_i$ in $\delta C_2$ and $\delta C_3$ come from transporting the target eccentricity vector into plane 1, $\delta k_{\mathrm{T}} = \delta k + h\delta\theta_i$ and $\delta h_{\mathrm{T}} = \delta h - k\delta\theta_i$; they remove the apparent change of eccentricity that a plane variation induces. The signs of $\delta C_5$ and $\delta C_6$ follow the directed definitions $C_5 \propto p_1 - p_2$ and $C_6 \propto q_2 - q_1$. In classical elements $\delta C_4$ is $a/\eta$ times the modified relative mean longitude of Sec. II.E. The Jacobian of the finite map at the identity is therefore the linear C-element transformation, and the relative eccentricity and inclination vectors appear as tangent-space representations of the transported eccentricity and of the inclination-sphere geometry.

The inverse follows in the same factored form, with $Q_C = q\delta C_5 + p\delta C_6$,

$$\begin{aligned}
\delta p &= -\frac{G}{2S}\,\delta C_5, \qquad \delta q = \frac{G}{2S}\,\delta C_6, \qquad \delta\theta_i = -\frac{Q_C}{S}, \\
\delta k &= \frac{k\,\delta C_1 - \delta C_2 + hQ_C}{S}, \qquad \delta h = \frac{h\,\delta C_1 - \delta C_3 - kQ_C}{S}, \\
\delta a &= \frac{\delta C_1 + 2a(h\,\delta h + k\,\delta k)}{\eta^2}, \qquad \delta\lambda = \frac{\eta}{a}\,\delta C_4 + \frac{\beta}{S}\,(h\,\delta C_2 - k\,\delta C_3) - \frac{q\,\delta C_5 + p\,\delta C_6}{S}
\end{aligned} \tag{53}$$

No division by eccentricity occurs, and the expressions remain regular in the circular and equatorial limits.

## A. Relative Position and Impulse Response in the Velocity Frame

For trajectory safety and sensor geometry the relative position is expressed in the velocity frame of the target, orbit 1 (Sec. II.G): $\hat{\mathbf{e}}_v$ along its velocity, $\hat{\mathbf{e}}_n$ along its orbit normal and $\hat{\mathbf{e}}_b = \hat{\mathbf{e}}_v \times \hat{\mathbf{e}}_n$, pointing outward in the plane. This is the tangential frame of Ref. [15], with the binormal and normal axes reversed; $L$ is the true longitude of spacecraft 1, and $\rho$, $\sigma$, $\kappa$, $v$, and $\gamma$ are those of Sec. II.A. To first order in the separation, the three components are

$$B = \frac{P_1(L)}{\rho\kappa}, \qquad N = \frac{C_5 \cos L + C_6 \sin L}{\rho}, \qquad V = \kappa\, C_4 + \frac{\sigma(\kappa^2+2)\, C_1 - 2\rho P_2(L) + 2\rho\,(kC_3 - hC_2) - 2\sigma\,(kC_2 + hC_3)}{\rho\, \eta^2 \kappa} \tag{54}$$

with $P_1$ and $P_2$ the polynomials of Sec. III.A. This is the tangential-frame mapping of Ref. [15, App. B] in equinoctial form, without division by eccentricity. Closed-form solutions in the velocity frame go back to Stern [47, App. K]; the eccentric ROE of Takubo and D’Amico [25] share the binormal and normal rows, while their velocity row weights the periapsis term by $\eta^3/(1 + e^2)$ instead of $\eta$. The term matters, for example, for the mixed hold trajectories of Ref. [18], an apse rotation combined with an offset in mean anomaly that cancels the along-track oscillation to first order in the eccentricity, leaving a hold point on V-bar with minimal along-track motion. For a circular reference orbit the expressions reduce to the traveling ellipse, $B = P_1(L)$, $V = C_4 - 2P_2(L)$, $N = C_5 \cos L + C_6 \sin L$. $C_4$ is evaluated at the current time, so that with coordinates given at an epoch it carries the along-track drift of Sec. II.E.

For an impulse $\Delta\mathbf{v}$ applied at true longitude $L$, the equinoctial Gauss equations [20, 21] give $\Delta\mathbf{E} = \mathbf{\Gamma}(L)\Delta\mathbf{v}$, and therefore

$$\Delta\mathbf{C} = \mathbf{J}\,\mathbf{\Gamma}(L)\,\Delta\mathbf{v} \tag{55}$$

Resolved in the velocity frame, this gives the first-order response of the coordinates to an impulse on spacecraft 2, the tangential-frame impulse matrix of Ref. [15] in equinoctial form:

$$\begin{aligned}
\Delta C_1 &= 2\,S/v\,\Delta V_V - 2\,S\sigma/(\rho v)\,\Delta V_B \\
\Delta\mathbf{C}_{23} &= -(2\,S/v)\hat{\mathbf{r}}(L)\Delta V_V + \{2\,S/(\rho v)\}[1/2\,(1 + e^2)\hat{\mathbf{t}}(L) + \mathbf{R}(\pi/2)\mathbf{e}]\Delta V_B \\
\Delta C_4 &= -2\,a\sigma/(\rho v)\,\Delta V_V - 2\,a/v\,\Delta V_B \\
\Delta\mathbf{C}_{56} &= \{S\kappa/(\rho v)\}\hat{\mathbf{t}}(L)\Delta V_N
\end{aligned} \tag{56}$$

where V, B, and N denote the impulse components along the velocity, binormal, and normal directions. The response separates the coordinates into control channels. In-plane impulses change $C_1$ to $C_4$ and never $C_5$, $C_6$; normal impulses change only $C_5$, $C_6$. A velocity-directed impulse changes $C_1$, moves the in-plane phasor along $-\hat{\mathbf{r}}(L)$, and changes $C_4$ only through the flight-path angle, $\sigma/\rho = \tan\gamma$, so not at all at the apsides; a binormal impulse changes $C_4$ directly and leaves $C_1$ unchanged at the apsides. For a circular orbit these expressions reduce to the familiar responses: a tangential burn changes $\delta a$ and $\delta\mathbf{e}$, a radial burn $\delta\mathbf{e}$ and $\delta\lambda$, and a normal burn only $\delta\mathbf{i}$.

The linear relative-node maneuver follows directly: a single normal impulse at a relative node, where N vanishes, removes $\Delta C_5$ and $\Delta C_6$, with $\Delta C$ the target relative orbit minus the current one, as in Sec. IV.E. The two nodes, $L_{\mathrm{rn}}$ and $L_{\mathrm{rn}} + \pi$, lie half a revolution apart, and the cheaper one has the smaller $|\Delta V_N|$:

$$\Delta V_N = \sqrt{\frac{\mu}{S^3}} \left[\Delta C_6 \,(k + \cos L_{\mathrm{rn}}) - \Delta C_5 \,(h + \sin L_{\mathrm{rn}})\right], \qquad L_{\mathrm{rn}} = \tan^{-1}(-\Delta C_5, \Delta C_6) \tag{57}$$

This is the first-order limit of the relative-node maneuver of Sec. III.E.

## B. Drift-Adjustment Maneuver

The drift-adjustment maneuver changes the dynamic phase over an integer number of revolutions by introducing, and later removing, a temporary semimajor-axis difference. A small $\delta a$ produces the mean-anomaly drift $\Delta M_{\mathrm{drift}} = -3\pi N_{\mathrm{orb}}\, \delta a/a$ over $N_{\mathrm{orb}}$ revolutions, and the phase to be adjusted is $\delta d = \delta C_4$. The required change is

$$\Delta d = \delta d_2 - \delta d_1 - \Delta d_{\mathrm{drift}}, \qquad \Delta d_{\mathrm{drift}} = \frac{a}{\eta}\, \Delta M_{\mathrm{drift}} \tag{58}$$

where $\Delta d_{\mathrm{drift}}$ is the phase accumulated naturally from the initial $\delta a$; the factor $a/\eta$ is the mean-anomaly coefficient of $\delta C_4$, consistent with the exact drift of $C_4$ in Sec. II.E. Two equal and opposite impulses along the local velocity at the same longitude, $N_{\mathrm{orb}}$ revolutions apart, $\Delta \mathbf{v}_1 = -\Delta V_{\parallel} \hat{\mathbf{v}}$ and $\Delta \mathbf{v}_2 = +\Delta V_{\parallel} \hat{\mathbf{v}}$ with $\Delta V_{\parallel} = n\eta^2 \Delta d/(6\pi\kappa N_{\mathrm{orb}})$ and $\kappa$ at the burn longitude, change the drift rate for the coast and restore the original $\delta a$, so that only $C_4$ changes. This is the equinoctial counterpart of the drift-rate modulation of Ref. [15].

## C. Non-Drifting Transfer

Classical rendezvous strategies phase at far range with drift and tangential impulses, and transfer at short range with radial impulses, which cause no drift in circular orbits [7]. The non-drifting transfer extends these short-range transfers to elliptic orbits with impulses perpendicular to the velocity, which reduce to radial impulses for circular orbits: it moves the spacecraft between two prescribed relative orbits, such as hold trajectories and safe orbits, while keeping the intermediate trajectory free of secular drift. In terms of the coordinates it complements the cotangential transfer: that transfer sets $C_1$ and $\mathbf{C}_{23}$ and leaves $C_4$ to follow from the departure longitude and the transfer time, whereas the non-drifting transfer keeps the drift condition of Sec. V and sets $\mathbf{C}_{23}$ and $C_4$. Its boundary conditions are therefore relative orbits rather than Cartesian points; a Cartesian variant with fixed terminal points is given in Ref. [18].

The transfer takes its simplest form in the non-singular Yamanaka–Ankersen-type coordinates $\delta\mathbf{Y} = \mathbf{H}\delta\mathbf{C}$ of Appendix A [4, 18]. Let $\delta\mathbf{E}_1^-$ and $\delta\mathbf{E}_2$ be the initial and desired terminal differential elements. A velocity-parallel component of the first impulse cancels the initial differential semimajor axis, $\delta a_1^+ = 0$, after which the in-plane motion is periodic; both states are then expressed in YA-type coordinates,

$$\delta \mathbf{Y} = \mathbf{H}\,\mathbf{J}\,\delta \mathbf{E}, \qquad \Delta \mathbf{Y} = \delta \mathbf{Y}_2 - \delta \mathbf{Y}_1^+ \tag{59}$$

where $\mathbf{H}$ depends only on $h$ and $k$ and is regular at zero eccentricity. For a first impulse at true longitude $L_1$, only three components of $\Delta \mathbf{Y}$ enter the transfer angle:

$$\begin{aligned} A_1 &= \Delta Y_1 - 2(k + \cos L_1)\,\Delta Y_2 + 2(h + \sin L_1)\,\Delta Y_3, \qquad A_2 = -2(\sin L_1\ \Delta Y_2 + \cos L_1\ \Delta Y_3), \\ \Delta L &= 2\,\tan^{-1}(A_1, A_2) \end{aligned} \tag{60}$$

with $\Delta L$ mapped to $0 < \Delta L \leq 2\pi$, and $\Delta L = \pi$ for $A_2 = 0$ and $A_1 \neq 0$. The first impulse is $\Delta \mathbf{v}_1 = \Delta V_{\parallel,1}\hat{\mathbf{v}}_1 + \Delta V_{\perp,1}\hat{\mathrm{r}}_{\perp,1}$ and the second $\Delta \mathbf{v}_2 = \Delta V_{\perp,2}\hat{\mathbf{r}}_{\perp,2}$, with $\hat{\mathbf{r}}_{\perp}$ the in-plane unit vector perpendicular to the velocity, pointing toward the attracting body ($-\hat{\mathbf{e}}_b$). The parallel part cancels $\delta a$ by the vis-viva relation, and its effect on $\lambda$, $h$, and $k$ is included in $\delta \mathbf{E}_1^+$ before $\Delta \mathbf{Y}$ is formed; the perpendicular impulses do no work and keep the transfer drift-free. With $\rho_j$ and $\kappa_j$ evaluated at $L_j$, $L_2 = L_1 + \Delta L$ and $v_1$ the reference speed at $L_1$,

$$\begin{aligned} \Delta V_{\parallel,1} &= -\frac{\mu\,\delta a_1^-}{2a^2 v_1}, \\ \Delta V_{\perp,1} &= \frac{w}{S}\,\frac{\rho_1 \kappa_1}{D}\left[\Delta Y_1 - (k + (1 + \rho_2)\cos L_2)\Delta Y_2 + (h + (1 + \rho_2)\sin L_2)\Delta Y_3\right], \\ \Delta V_{\perp,2} &= -\frac{w}{S}\,\frac{\rho_2 \kappa_2}{D}\left[\cos \Delta L\ \Delta Y_1 - (k\cos \Delta L + (1 + \rho_1)\cos L_2)\Delta Y_2 + (h\cos \Delta L + (1 + \rho_1)\sin L_2)\Delta Y_3\right], \\ D &= (1 + \rho_1) - (1 + \rho_2)\cos \Delta L \end{aligned} \tag{61}$$

The transfer angle is fixed by the boundary conditions, and circular reference orbits are ordinary cases. The transfer is costly and meant for short ranges, below a few kilometers, where the linear design is accurate to better than 1% (Sec. VI); it is therefore treated only in its linear form.

## D. Linear Cotangential Transfer

The linear cotangential transfer is the maneuver most directly tied to $C_1$, $C_2$, and $C_3$: two impulses along the local velocity produce a transfer tangent to the initial relative orbit at departure and to the terminal one at arrival, generalizing the Hohmann transfer to elliptic rendezvous [14, 15]. For a coordinate difference $\Delta \mathbf{C}$ and departure longitude $L_1$,

$$\begin{aligned} \Delta P_1 &= \Delta C_1 + \Delta C_2 \cos L_1 + \Delta C_3 \sin L_1, \\ \Delta P_2 &= \Delta C_2 \sin L_1 - \Delta C_3 \cos L_1, \\ \Delta L &= 2\,\tan^{-1}(\Delta P_1, \Delta P_2) \end{aligned} \tag{62}$$

with the branch chosen for a positive transfer arc. Both impulses are along the local velocity. With the normalized impulses $\Delta V_j^* = 2\Delta V_j / v_j$ and $\Delta C_s^2 = \Delta C_2^2 + \Delta C_3^2 - \Delta C_1^2$, the solution of Ref. [15] reads

$$\Delta V_1^* = -\frac{\Delta C_s^2}{2S\,\Delta P_1}, \qquad \Delta V_2^* = \frac{\Delta C_1}{S} - \Delta V_1^*, \qquad \Delta \mathbf{v}_j = 1/2\ \Delta V_j^*\, \mathbf{v}_j \tag{63}$$

where $\mathbf{v}_j$ is the reference velocity at the departure and arrival points and S the reference semi-latus rectum. $\Delta C_s^2 \geq 0$ exactly when the two relative orbits intersect (Sec. IV.E); $\Delta P_1$ can then vanish and the impulses become unbounded and of opposite sign, the singularity that the crossing maneuver avoids. $C_4$ is not controlled independently; it follows from the departure longitude and the transfer conic. The impulses converge at first order to those of the nonlinear transfer of Sec. III.B.

### E. Linear Orbit-Crossing Maneuver

For two linearized in-plane relative trajectories with $\Delta \mathbf{C} = \mathbf{C}_2 - \mathbf{C}_1$, the scaled separation normal to the velocity is proportional to $\Delta P_1(L)$. With $\Delta C_e = \sqrt{\Delta C_2^2 + \Delta C_3^2}$ and $\Delta C_2 = \Delta C_e \cos L_e$, $\Delta C_3 = \Delta C_e \sin L_e$, the trajectories intersect if and only if $|\Delta C_1| \leq \Delta C_e$, at longitudes satisfying

$$\cos(L - L_e) = -\frac{\Delta C_1}{\Delta C_e} \tag{64}$$

Equality gives tangency and strict inequality two intersections. At a crossing longitude $L$, a single in-plane impulse transfers the spacecraft between the two relative orbits, where the cotangential transfer is singular or a one-impulse transition is preferred:

$$\Delta \mathbf{v} = \frac{n}{2\eta^3 \kappa}\{[(1 + e^2)\,\Delta C_1 - 2\,(k\,\Delta C_2 + h\,\Delta C_3)]\hat{\mathbf{v}} + 2\rho\,\Delta C_e \sin(L - L_e)\ \hat{\mathbf{r}}_\perp\} \tag{65}$$

with $\rho$ and $\kappa$ at $L$, $n$ the mean motion and $\hat{\mathbf{r}}_\perp$ the in-plane unit vector perpendicular to the velocity, as in Sec. IV.C. The tangential part cancels the semimajor-axis difference, $\eta^4 \delta a = (1 + e^2)\Delta C_1 - 2(k\Delta C_2 + h\Delta C_3)$; the perpendicular part vanishes at tangency, and its sign follows that of $\sin(L - L_e)$ at the chosen crossing.

## V. Drift-Free, Co-elliptic, and Safe Orbits

The coordinates give direct conditions for the relative trajectories used in rendezvous strategies [15]. All vectors below are resolved in the orbit-1 frame, with $\mathbf{e}_1 = [k_1 \quad h_1]^{\mathrm{T}}$ and $\mathbf{C}_{23} = [C_2 \quad C_3]^{\mathrm{T}}$, and the target is orbit 1 (Sec. II.G).

The relative orbit is drift-free, that is, periodic, when $a_2 = a_1$. To first order this reads $(1 + e_1^2)C_1 = 2\mathbf{e}_1 \cdot \mathbf{C}_{23}$, the first row of the inverse Jacobian of Sec. IV. Exactly, using $\mathbf{e}_{\mathrm{T}} = (S_2 \mathbf{e}_1 - \mathbf{C}_{23})/S_1$,

$$S_1^2 \, S_2 = a_1 (S_1^2 - |S_2 \, \mathbf{e}_1 - \mathbf{C}_{23}|^2), \qquad S_2 = S_1 + C_1 \tag{66}$$

which is a quadratic in $S_2$. Only the along-apse component of the shape vector enters the drift condition, whereas only the across-apse component enters the apse correction of $C_4$ (Sec. II.E). The mixed hold trajectories of Ref. [18] are finite apse rotations, $C_1 = 0$ and $\mathbf{C}_{23} = S_1 \left[ \mathbf{e}_1 - \mathbf{R} \left( \frac{C_4}{2a_1} \right) \mathbf{e}_1 \right]$ with the hold distance $C_4$, and therefore drift-free at any separation.

The linear co-elliptic orbit [15, 48], $\delta e = -e \, \delta a / a$ with $\delta\omega = 0$, is equivalent to $\delta(ae) = 0$ with an unchanged apse line. Since $ae$ is the distance between the focus and the center of the ellipse, its finite counterpart is a coplanar ellipse with the same foci:

$$a_2 \, \mathbf{e}_{\mathrm{T}} = a_1 \, \mathbf{e}_1 \quad \Leftrightarrow \quad \mathbf{C}_{23} = \left( S_2 - S_1 \, \frac{a_1}{a_2} \right) \mathbf{e}_1 \tag{67}$$

Confocal ellipses with different semimajor axes never intersect. This is the definition of co-elliptic orbits used in hodograph targeting [42]. To first order $\mathbf{C}_{23} = 2\delta a \mathbf{e}_1$ and $C_1 = (1 + e^2)\delta a$, the values of Ref. [15]. The co-elliptic orbit tangent to a given conic, with semi-latus rectum $S_s$ and eccentricity vector $\mathbf{e}_{s,\mathrm{T}}$ in plane 1, follows from $|C_1| = C_e$ as a quadratic in its semimajor axis a:

$$\left( 1 - \left| \mathbf{e}_{s,\mathrm{T}} \right|^2 \right) a^2 - 2 S_s \, a + S_s^2 - \left( 1 - \left| \mathbf{e}_{s,\mathrm{T}} \right|^2 \right) (a_1 e_1)^2 + 2 S_s \, a_1 \left( \mathbf{e}_1 \cdot \mathbf{e}_{s,\mathrm{T}} \right) = 0 \tag{68}$$

This is the exact counterpart of Eq. (66) of Ref. [15]. For a circular orbit 1 the co-elliptic orbits are circles, and the two roots are the periapsis and apoapsis radii of the given conic.

For safe orbits, to first order (Sec. IV.A), the scaled binormal and normal coordinates trace

$$\rho \kappa B = C_1 + C_e \cos(L - L_e), \qquad \rho N = \chi \, C_e \sin(L - L_{\mathrm{rn}}), \qquad L_e = \tan^{-1}(C_3, C_2), \qquad \chi = \frac{C_i}{C_e} \tag{69}$$

where $\chi$ is the amplitude ratio ($\lambda$ in Ref. [15]). The phase between the relative node and the in-plane motion is

$$\tau_0 = L_{\mathrm{rn}} - L_e = \tan^{-1}\{ -(C_2 C_5 + C_3 C_6), \; C_2 C_6 - C_3 C_5 \} \tag{70}$$

Eccentricity/inclination vector separation, $\tau_0 = 0$ or $\pi$, is therefore $C_2 C_5 + C_3 C_6 = 0$: the plane crossing occurs where the in-plane separation $P_1$ is extremal. The degenerate straight-line projection, $\tau_0 = \pm \pi/2$, is $C_2 C_6 - C_3 C_5 = 0$. A safe orbit with given $C_e$, $L_e$, $\chi$, and $\tau_0$ has $(C_5, C_6) = \chi C_e (-\sin L_{\mathrm{rn}}, \cos L_{\mathrm{rn}})$ with $L_{\mathrm{rn}} = L_e + \tau_0$, and $C_1$ follows from the drift condition. All quantities are measured in the equinoctial frame of orbit 1, so the definitions remain regular for circular and equatorial reference orbits. As in Ref. [15], the family boundary is closest to the origin at periapsis, where both scaling factors are largest. A drifting safe orbit can be built in two ways: by keeping $\mathbf{C}_{23}$ and changing $C_1$ through the drift condition, which shifts the center of the scaled ellipse, or by superposing a co-elliptic offset on a drift-free safe orbit, $C_1 \rightarrow C_1 + (1 + e^2)\delta a$ and $\mathbf{C}_{23} \rightarrow \mathbf{C}_{23} + 2\delta a \mathbf{e}_1$.

A safe orbit can be required to pass through a prescribed relative position $(V^*, B^*, N^*)$ at a prescribed time, which fixes the true longitude $L^*$ of the reference spacecraft through Kepler’s equation. Given $\delta a$, $\chi$, and $\tau_0$, the first-order expressions of Sec. IV.A give a linear system for $C_2$ and $C_3$:

$$\begin{bmatrix} \cos L^* + \frac{2k}{1+e^2} & \sin L^* + \frac{2h}{1+e^2} \\ \chi \sin(L^* - \tau_0) & -\chi \cos(L^* - \tau_0) \end{bmatrix} \begin{bmatrix} C_2 \\ C_3 \end{bmatrix} = \begin{bmatrix} \rho\kappa B^* - \frac{\eta^4 \, \delta a}{1+e^2} \\ \rho N^* \end{bmatrix} \tag{71}$$

$C_1$ then follows from the drift condition, $C_5$ and $C_6$ from $\chi$ and $\tau_0$, and $C_4$ from the V component. The determinant, $-\chi[\cos \tau_0 + \{2e/(1 + e^2)\} \cos(L^* - \tau_0 - \varpi)]$, reproduces the singular configurations of Ref. [15]. The exact solution follows by Newton iteration on the exact relative position, keeping the exact drift condition and the definitions of $\chi$ and $\tau_0$; two iterations suffice.

# VI. Numerical Examples

This section first shows the convergence of the finite coordinates to the linear theory and then applies them to the rendezvous strategy of Ref. [15], revisited at a larger scale. Both computations start from the absolute elements of both spacecraft, available at these ranges from absolute or relative GNSS navigation, so that the comparisons isolate the errors of the linear C-elements and of the linear maneuvers. A linear navigation function that maps a Cartesian relative state into element differences would add a much larger error, because it misreads the curvature of the RTN frame as a difference in size.

To show the convergence to the linear theory, consider the reference orbit of Ref. [15], with $a$ = 13,394 km, $e$ = 0.2 and $i$ = 15°, and a secondary orbit $\mathbf{E}_2 = \mathbf{E}_1 + \varepsilon\delta\mathbf{E}$ along an arbitrarily chosen fixed direction $\delta\mathbf{E} = [1 \text{ km} \quad 2 \times 10^{-4} \text{ rad} \quad 1 \times 10^{-4} \quad -1.5 \times 10^{-4} \quad 1.2 \times 10^{-4} \quad -0.8 \times 10^{-4}]^{\mathrm{T}}$. The difference between the finite coordinates and their linear prediction $\delta\mathbf{C} = \varepsilon\mathbf{J}\delta\mathbf{E}$ falls quadratically with the separation for every coordinate (Fig. 3, left): the fitted slopes are 2 over four and a half decades of separation, from 50 m to about 1500 km, and the difference is $1.9 \times 10^{-5}$ km at a separation of 1 km. The same holds near the singularities of classical elements, for $e = 0.01$ and $i$ = 0.5° (Fig. 3, right), where the Jacobian of Sec. IV agrees with numerical derivatives to better than $10^{-10}$: over the same range, $C_1$, $C_2$, $C_3$, $C_5$, and $C_6$ converge quadratically. Only $C_4$ steepens, for this direction, above about 10 km, toward slope 3: near a circular, equatorial orbit its second-order term is several hundred times smaller than in Fig. 3, left, so that the third-order term dominates at larger separations.

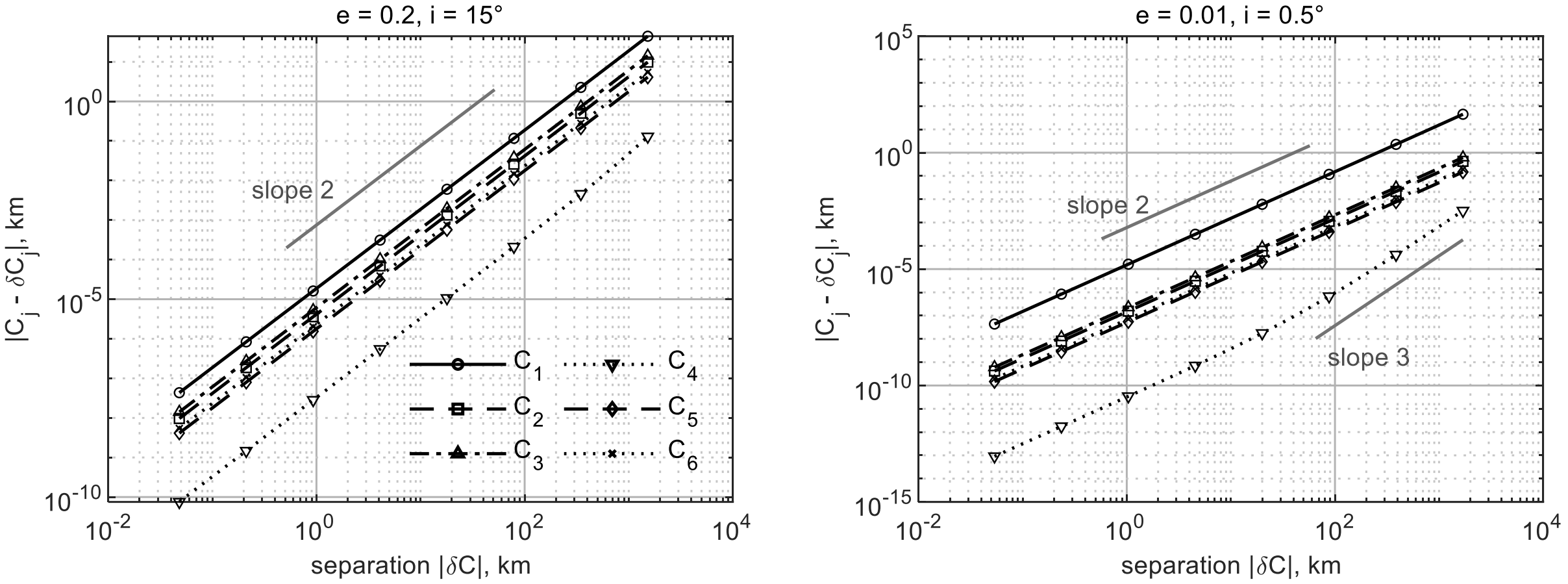

**Fig. 3 Convergence of the finite coordinates to the linear theory; left: e = 0.2, i = 15°; right: e = 0.01, i = 0.5°.**

The rendezvous strategy of Ref. [15] is revisited because it combines most of the maneuvers of Sec. III and exercises most of the theory: the safe orbit with alignment and the co-elliptic orbit that connects to it (Sec. V), the cotangential transfer, the drift adjustment, the relative-node maneuver, and the insertion at a common point. The strategy is pre-computed here as a sequence of impulses; the maneuvers themselves are intended for incorporation into a closed-loop onboard guidance with a finite state machine and maneuvers computed in real-time, such as that of Buratti et al. [49]. In closed loop the alignment miss reported below would be corrected by retargeting; the finite design avoids the corrections caused by the linearization. The reference orbit of Ref. [15] has a semimajor axis of 13,394 km, and the separations of its example, at most 2 km, are too small for orbit curvature to matter. All distances of the example are therefore multiplied by a scale factor (Table 2); scale 1 recovers the original example, and at scale 1000, as used here, the numbers of Ref. [15] reappear in kilometers instead of meters.

The strategy is designed backward from the alignment up to the co-elliptic drift orbit, which the cotangential transfer then targets, as in Ref. [15]. The safe orbit passes through the alignment point at the alignment epoch (Sec. V); the drift orbit is the co-elliptic orbit tangent to it, and the insertion M5 takes place at the tangency longitude. The cotangential transfer M1–M2 connects the initial orbit to the drift orbit; M2 also starts the drift adjustment, which ends with M4 at the same longitude, $N_{orb}$ revolutions later; the out-of-plane maneuver M3 takes place at the cheaper relative node between M2 and M4. The linear design uses the linear maneuvers of Sec. IV, which state those of Ref. [15] in equinoctial elements; at scale 1 it reproduces the maneuver times and impulses of Ref. [15] for $e = 0.2$ to the digits given there, which confirms the equinoctial form of these algorithms. The finite design is exact: its drift orbit lies in the plane of the safe orbit, so that M5 changes only the speed; M3 is the exact relative-node maneuver; and the drift adjustment uses the period of the phasing orbit, so that the chaser returns to the same point. Both designs start from the same state, with the same times of M1 and of the alignment, and are executed with exact Keplerian motion; the burns of the linear design are applied in the RTN frame of the target or of the chaser. Executed with linear dynamics, the linear design meets the alignment point to $10^{-13}$ km, which verifies its implementation.

The finite drift adjustment is exact. Between M2 and M4 the chaser flies $N_{\mathrm{ph}}$ revolutions of a phasing orbit; with $t_4 = t_5 - \tau_d - mT_d$, where $\tau_d$ is the flight time on the drift orbit from the return point to the insertion point and $T_d$ its period, $N_{\mathrm{ph}} \leq 2$ and the integer $m$ are chosen to bring $T_{\mathrm{ph}}$ closest to $T_d$. M2 then sets the speed of the phasing orbit along the drift-orbit velocity $\hat{\mathbf{v}}_2$ at its point $r_2$:

$$T_{\mathrm{ph}} = \frac{t_4 - t_2}{N_{\mathrm{ph}}}, \qquad a_{\mathrm{ph}} = \left[\mu \left(\frac{T_{\mathrm{ph}}}{2\pi}\right)^2\right]^{1/3}, \qquad \mathbf{v}_2^+ = \sqrt{\mu \left(\frac{2}{r_2} - \frac{1}{a_{\mathrm{ph}}}\right)}\ \hat{\mathbf{v}}_2 \tag{72}$$

so that M2 combines the arrival burn of the cotangential transfer with the start of the phasing orbit. After $N_{\mathrm{ph}}$ revolutions the chaser is back at the point of M2, rotated with the plane change of M3, and M4 restores the velocity of the drift orbit there.

**Table 2 Rendezvous scenario (after Table 1 of Ref. [15]; distances multiplied by the scale factor)**

| Parameter | Ref. [15] | This section, scale 1000 |
| --- | --- | --- |
| Gravitational parameter | 398,600.61 $km^3/s^2$ | 398,600.61 $km^3/s^2$ |
| Semimajor axis of the target | 13,394 km | 13,394 km |
| Eccentricity | 0–0.5 | 0.2 |
| Inclination, RAAN, argument of periapsis | 15°, 30°, 25° | 15°, 30°, 25° |
| True anomaly of the target at t = 0 | 50° | 50° |
| Initial co-elliptic orbit: altitude below the target | 100 m | 100 km |
| Initial along-track coordinate $C_4$ | −2000 m | −2000 km |
| Alignment point [V, N, B][a] | [−80, −43.3, 25] m | [−80, −43.3, 25] km |
| Safe orbit: $\delta a$, $\chi$ ($\lambda$ in Ref. [15]), $\tau_0$ | 0, 1, 0° | 0 (exact), 1, 0° |
| True anomaly of the target at alignment | 130° | 130° |
| Revolutions between M2 and M4, Norb | 2 | 2 |
| Time of M1 | 0.167 h | 0.167 h |

[a]VNB frame of the target; the point [−80, 43.3, −25] m of Ref. [15] is given in a frame with Y = −N and Z = −B.

Table 3 lists the maneuver times and ΔV. At scale 1000 the ΔV of the linear design in m/s nearly equals that of Ref. [15] in mm/s; the small differences arise because the linear design now starts from the exact co-elliptic orbit rather than from the linear initial elements. The two designs differ by at most 0.08 h in the maneuver times and by 0.5% in the total $\Delta V$, but the linear design misses the alignment point by 5.3 km, 6% of the 94 km alignment range, when its burns are applied in the RTN frame of the chaser, and by 19.3 km, 20%, in that of the target; the finite design meets the alignment point to rounding error.

**Table 3 Maneuver times and $\Delta V$ for e = 0.2: Ref. [15] and the linear and finite designs at scale 1000**

| Maneuver | Ref. [15]: t, h | Ref. [15]: $\Delta V$, mm/s | Linear: t, h | Linear: $\Delta V$, m/s | Finite: t, h | Finite: $\Delta V$, m/s |
|---|---|---|---|---|---|---|
| M1 | 0.167 | 4.28 | 0.167 | 4.272 | 0.167 | 4.175 |
| M2 | 2.306 | 3.02 | 2.303 | 3.030 | 2.289 | 3.269 |
| M3 | 5.901 | 19.18 | 5.901 | 19.179 | 5.941 | 19.328 |
| M4 | 10.877 | 2.54 | 10.873 | 2.540 | 10.799 | 2.384 |
| M5 | 12.363 | 8.87 | 12.363 | 8.871 | 12.363 | 8.933 |
| Total | | 37.89 | | 37.89 | | 38.09 |
| Alignment error | | | | 5.3 km[b] | | $< 10^{-8}$ km |

[b]Burns in the RTN frame of the chaser; 19.3 km in the RTN frame of the target. Alignment range 94 km.

For scales from 10 to 1000, the alignment error of the linear design, relative to the alignment range, grows in proportion to the range, as expected of a second-order effect. With the burns in the frame of the target it reaches 1% at a range of about 8 km and 10% at about 60 km; with the burns in the frame of the chaser it is about half as large. The finite design is exact at all scales. For this orbit the linear design is therefore adequate below a range of a few kilometers, whereas the finite formulation has a clear benefit beyond some tens of kilometers. Since the error is governed by the ratio of the separation to the size of the orbit, the threshold is lower for lower orbits: for a circular orbit at 500 km altitude ($a = 6878$ km), the linear alignment error reaches 1% of the range at an alignment range of about 2 km, with an initial separation of about 40 km, and 10% at about 17 km.

Figure 4 shows the trajectories at scale 1000 in the VNB frame of the target. They compare the finite design with the linear design, its burns executed in the RTN frame of the chaser, and with the linear prediction of the plan, in light grey: the initial element differences propagated linearly and mapped linearly into the VNB frame, as in the figures of Ref. [15]. At M1 the prediction places the chaser about 170 km higher than it is, because the linear map omits the curvature of the frame at a separation of 2000 km; the two converge as the separation decreases.

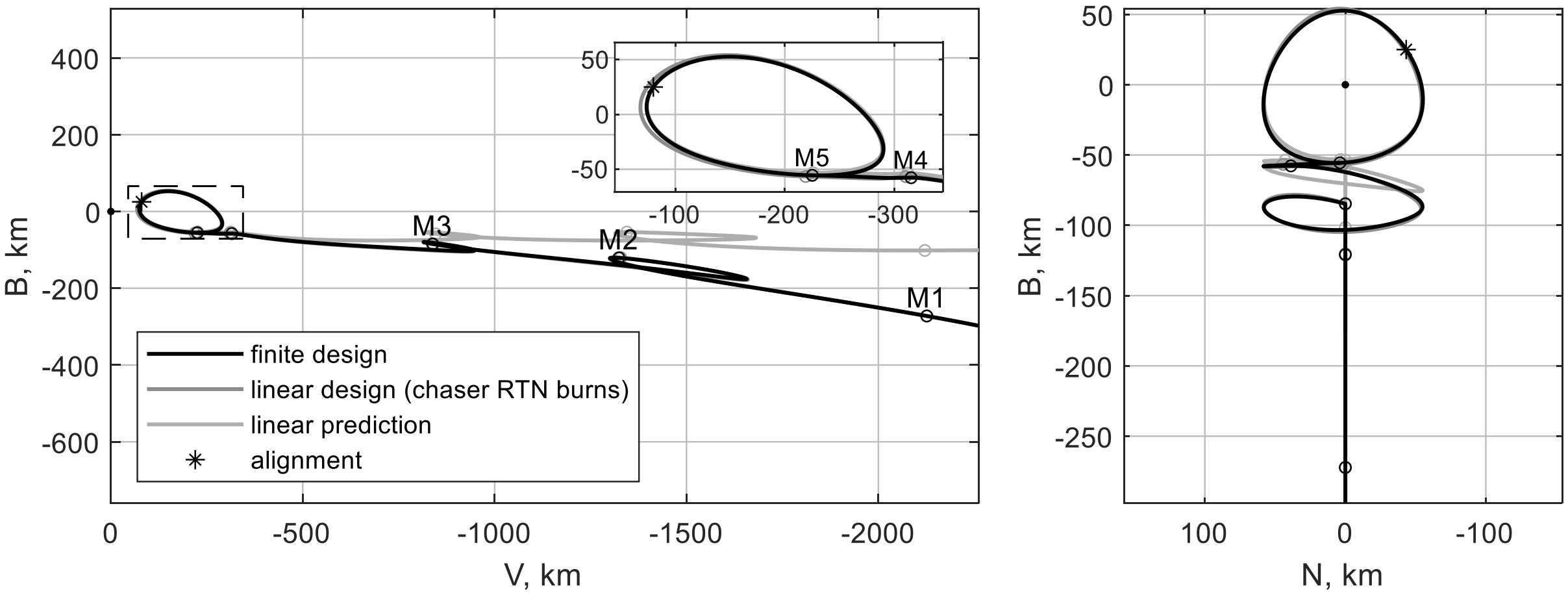

**Fig. 4 Rendezvous trajectory in the target VNB frame: V–B view (left) and N–B view along the velocity (right).**

Figure 5 shows where the error of the linear design arises. It plots the error of the linear prediction of the plan in the C-elements of the target, $\mathbf{J}(\delta\mathbf{E} - \delta\mathbf{E}_{\text{lin}})$, along the scenario at scale 1000, where $\delta\mathbf{E}$ are the element differences of the exactly executed trajectory and $\delta\mathbf{E}_{\text{lin}}$ those predicted with linear dynamics. Almost all of it is created at M1: the cotangential transfer, computed linearly at a range of 2000 km, leaves an error of 0.4 to 0.7 km in $C_1$, and the resulting drift accumulates in $C_4$ until the alignment; with the burns in the frame of the target, M1 also adds 3.8 km to $C_4$ directly, because the transverse direction of the target is inclined by 10° at the chaser. The relative-node maneuver M3 adds 2.9 km to $|\mathbf{C}_{56}|$. This reflects the behavior shown in Fig. 3: the linear coordinates differ from the finite ones in proportion to the square of the separation. The ranges considered here are extreme: an initial separation of 2000 km is 8.6° of arc at the semimajor axis, far beyond the range in which linear relative motion is normally applied.

The two execution frames trade one error for another. Applied in the RTN frame of the chaser, a tangential burn changes the energy as planned; but the burn acts at the longitude of the chaser, about 10° from that of the target at M1, and the response of the eccentricity vector, which turns with the longitude of the burn, is rotated by that angle. With $|\Delta\mathbf{C}_{23}| \approx 18$ km at M1, this gives the error of about 3.4 km in $|\mathbf{C}_{23}|$ in Fig. 5. Applied in the RTN frame of the target, the burn keeps its inertial direction but is tilted by the same angle against the local frame of the chaser, which changes the energy; the resulting drift accumulates in $C_4$ until the alignment. The drift dominates, which is why the burns in the frame of the chaser meet the alignment point more closely.

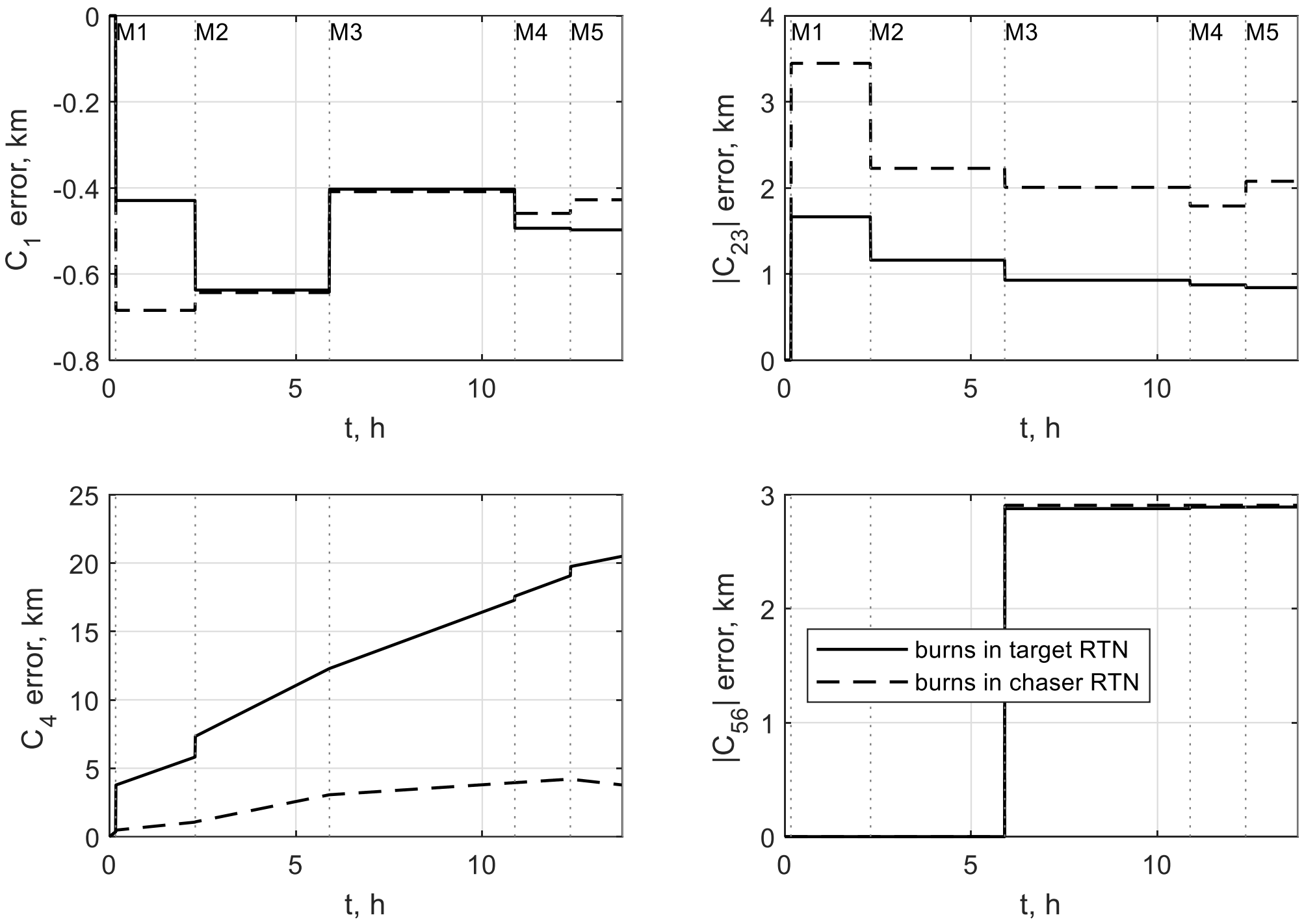

**Fig. 5 Error of the linear prediction of the rendezvous plan in the C-elements of the target.**

## VII. Conclusions

This paper introduced finite, non-singular orbit-pair coordinates built directly from equinoctial elements, with exact forward and inverse maps for every pair of orbital planes except antipodal poles. The construction rests on two spheres charted stereographically by the equinoctial elements: the relative-plane coordinates are the plane variables of the secondary orbit in the reference frame; the connection angle and the apse correction, which the phase coordinate removes, are triangle areas on these spheres. Linearization recovers the linear C-elements and non-singular Yamanaka–Ankersen-type constants, in which the non-drifting transfer takes its simplest form; this gives a geometric meaning to variables first introduced through linearized dynamics.

The coordinates make orbit-pair properties algebraic and operational. The crossing condition, which compares the relative semi-latus rectum with the amplitude of the in-plane shape, classifies the pair as intersecting, tangent, or disjoint; exact cotangential and crossing maneuvers follow from the size and shape coordinates, and exact relative-node maneuvers from the relative-plane coordinates; and the cotangential transfer diagram is the relative hodograph. The finite coordinates describe rendezvous at any separation, and about circular as well as elliptic orbits, within one non-singular geometry, of which the linear theory is the first-order limit.

In the rendezvous example at scale 1000, the finite design meets its alignment point to better than $10^{-8}$ km, whereas the linear design misses it by 5.3 km, 6% of the 94 km alignment range, an error that grows with the square of the range. The principal benefit, however, is not only the removal of this error: the coordinates preserve the familiar design variables of linear relative motion at finite separation, so that offset, relative shape, plane separation, phase, crossing, and tangency keep their meaning at any range. Natural extensions are perturbed orbit-pair dynamics, nonlinear relative navigation, collision prediction that combines the crossing geometry with phase coincidence, the use of existing hodograph methods with the exact relative hodograph, and closed-form nonlinear relative trajectories obtained directly from the orbit-pair coordinates.

## Appendix A: Non-Singular Yamanaka–Ankersen-Type Coordinates

The YA-type coordinates are $\delta\mathbf{Y} = \mathbf{H}\delta\mathbf{C}$, where

$$
\mathbf{H} = \frac{1}{\eta^2}\begin{bmatrix}
0 & 0 & 0 & \eta^4 & 0 & 0 \\
h & 0 & -1 & -k\eta^2 & 0 & 0 \\
k & -1 & 0 & h\eta^2 & 0 & 0 \\
-\frac{1+e^2}{2} & k & h & 0 & 0 & 0 \\
0 & 0 & 0 & 0 & -\eta^2 & 0 \\
0 & 0 & 0 & 0 & 0 & -\eta^2
\end{bmatrix} \tag{73}
$$

The map contains no division by $e$ and is singular only at the parabolic boundary $\eta^2 = 0$. $\delta Y_1$ is proportional to the dynamic phase; $\delta Y_2$, $\delta Y_3$ combine in-plane shape and phase; $\delta Y_4$ carries the relative-size (drift) contribution; and $\delta Y_5$, $\delta Y_6$ equal $-\delta C_5$, $-\delta C_6$. The inverse is

$$
\begin{aligned}
&\delta C_4 = \frac{\delta Y_1}{\eta^2}, \quad \delta C_1 = -2(\delta Y_4 + h\,\delta Y_2 + k\,\delta Y_3), \quad \delta C_2 = k\,\delta C_1 + h\,\delta Y_1 - \eta^2 \delta Y_3, \\
&\delta C_3 = h\,\delta C_1 - k\,\delta Y_1 - \eta^2 \delta Y_2, \quad \delta C_{5,6} = -\delta Y_{5,6}
\end{aligned} \tag{74}
$$

For a circular reference orbit, $\delta\mathbf{Y} = [\delta C_4 \quad -\delta C_3 \quad -\delta C_2 \quad -\delta C_1/2 \quad -\delta C_5 \quad -\delta C_6]^{\mathrm{T}}$, with no periapsis direction required. $\mathbf{H}$ is a linear map only; it does not define a finite YA coordinate system.

## Funding Sources

This research received no specific grant from any funding agency in the public, commercial, or not-for-profit sectors.

# Data Availability Statement

All results can be reproduced from the closed-form expressions given in the paper and the scenario parameters in Table 2, which follow Ref. [15].

# Acknowledgments

The translation of the cotangential-transfer and safe-orbit algorithms of Refs. [15, 18] to equinoctial elements was started while the author was working at GMV. The author thanks ClearSpace for supporting the preparation of this paper.

Generative AI (Claude, Anthropic; Microsoft 365 Copilot) was used, in part to gain experience with these tools: to edit the text, draft passages from the author’s notes and derivations, typeset equations, locate literature, check algebraic identities, and write MATLAB code for the numerical examples, partly re-implementing the author’s existing algorithms; it also proposed the $SU(2)$ treatment of the plane rotation, which the author evaluated against the literature. The author checked every reference against the original source, verified the results with his own astrodynamics library and against the published results of Ref. [15], reviewed all AI-assisted content, and takes full responsibility for it.